\documentclass[aps,reprint,twocolumn,amsmath,nobalancelastpage,superscriptaddress,amssymb,prb]{revtex4-2}

\usepackage{ragged2e}
\usepackage{graphics}
\usepackage{graphicx}
\usepackage{braket}
\usepackage{empheq}
\usepackage{mathtools}
\usepackage{titletoc}
\usepackage{booktabs}
\usepackage{siunitx}
\usepackage{amsmath}  %
\usepackage{mathrsfs}  %
\usepackage{subcaption}
\newcommand{\al}{\alpha}
\newcommand{\be}{\beta}
\newcommand{\de}{\delta}
\newcommand{\io}{{\rm i}}
\newcommand{\p}{\pi}
\newcommand{\s}{\sigma}
\newcommand{\f}{\phi}
\newcommand{\w}{\omega}
\newcommand{\W}{\Omega}
\newcommand{\De}{\Delta}

\newcommand{\round}[1]{\left( #1 \right)}
\renewcommand{\square}[1]{\left[ #1 \right]}
\newcommand{\curly}[1]{\left\{#1\right\}}
\newcommand{\sang}[1]{\langle #1 \rangle}
\newcommand{\beq}{\begin{equation}}
\newcommand{\eeq}{\end{equation}}
\newcommand{\br}{{\bf r}}
\newcommand{\bS}{{\bf S}}
\newcommand{\bJ}{{\bf J}}
\renewcommand{\bm}{{\bf m}}
\newcommand{\bk}{{\bf k}}
\newcommand{\bq}{{\bf q}}
\newcommand{\hG}{\hat G}

\DeclareMathOperator{\tr}{Tr}
\newcommand{\bh}{\boldsymbol{h}}
\newcommand{\bx}{{\bf x}}
\newcommand{\bs}{{\boldsymbol{s}}}
\newcommand{\bta}{{\boldsymbol{\tau}}}
\newcommand{\hta}{\hat{\tau}}
\newcommand{\bDe}{{\boldsymbol \De}}
\usepackage{caption}
\DeclareCaptionJustification{justified}{\justifying}
\usepackage{bibunits}
\defaultbibliographystyle{apsrev4-2}
\defaultbibliography{ref}
\usepackage{etoolbox}
\makeatletter
\newcount\bibstartnumber
\def\biblastlabel{LastBibItem}
\patchcmd{\NAT@thebibliography}
  {\global\c@NAT@ctr\z@}
  {\global\c@NAT@ctr\bibstartnumber}
  {}{\PackageError{splitbibliography}{Cannot preserve reference numbering}{}}
\patchcmd{\endthebibliography}
  {\label{LastBibItem}}{\label{\biblastlabel}}
  {}{\PackageError{splitbibliography}{Cannot separate bibliography labels}{}}
\makeatother

\usepackage[hidelinks]{hyperref}
\begin{document}
\title{Theory of defects in a dissipative XY model}
\author{Samarth Kapoor}
\email{Samarth.Kapoor@qc.cuny.edu}
\affiliation{Department of Physics, Queens College of the City University of New York, Queens, New York 11367, USA}
\affiliation{Physics Doctoral Program, Graduate Center of the City University of New York, New York, NY 10016, USA}
\author{So Takei}
\email{So.Takei@qc.cuny.edu}
\affiliation{Department of Physics, Queens College of the City University of New York, Queens, New York 11367, USA}
\affiliation{Physics Doctoral Program, Graduate Center of the City University of New York, New York, NY 10016, USA}
\affiliation{Department of Materials Physics, Nagoya University, Nagoya, Aichi 464-8603, Japan}\date{\today}

\begin{abstract}
Recent spin transport-based proposals to detect the Berezinskii–Kosterlitz–Thouless (BKT) transition in van der Waals easy-plane magnets involve opening the systems to metallic reservoirs. The metallic leads introduce dissipative effects that necessitate a dynamical description of the defects beyond the static XY model. However, existing formulations introduce these defects using different theoretical approaches despite their common origin, the compactness of the XY phase, motivating the construction of a unified defect theory. To this end, we apply an extended Villain formulation to a magnet-metal heterostructure, where the defects in the resulting dissipative XY model correspond to the winding sectors of the underlying gauge theory and are naturally identified with space-time vortex loops. We show that these vortex loops can be expressed in terms of basis defects associated with individual space-time sites: instant vortices and phase slips. In contrast to previous treatments, we find that these instant vortices and phase slips {\em remain coupled in the low-energy effective theory}. The BKT correlations are recovered for the isolated magnet, accompanied by the proliferation of phase slips and vanishing unequal-time correlations. This analysis provides a systematic framework for investigating the phases of open easy-plane magnets and relating their defect dynamics to experimentally accessible correlation functions.
\end{abstract}
\maketitle

\begin{bibunit}

\section{Introduction}
\label{sec:introduction}
The classical two-dimensional XY model undergoes a Berezinskii–Kosterlitz–Thouless (BKT) thermal phase transition from a quasi-long-range ordered state to a high-temperature paramagnetic phase.~\cite{berezinskiiJETP71,kosterlitzJPC73} A clear analytical picture is obtained in the Villain approximation by mapping its partition function to that of a Coulomb gas of vortices.~\cite{villainJPF75} By analyzing the renormalization group (RG) flow of a closely related sine-Gordon theory, one finds a line of critical points that is destroyed at high temperatures.~\cite{josePRB77,amitJPA80} The signatures of this phase transition have been observed in superfluid $^{4}$He films,~\cite{rudnickPRL78,bishopPRL78} thin superconducting films,~\cite{epsteinPRL81,hebardPRL80} Josephson junction arrays,~\cite{resnickPRL81} ultracold atomic gases,~\cite{hadzibabicNAT06,krugerPRL07,cladePRL09} and layered magnets~\cite{hirakawaJAP82,heinrichPRL03b,huNATC20,liNATC20}. However, isolating the low-temperature BKT phase in layered magnets remains challenging because of their quasi-two dimensional nature, where even weak interlayer coupling can stabilize long-range magnetic order.~\cite{pokrovskiiJETP74,hikamiPTP80,irkhinPRB99}

The advances in the synthesis and tuning of atomically thin easy-plane van der Waals magnets~\cite{burchNAT18,huangNATM20,manasvaleroNEWT25} --- for example, CrCl$_3$~\cite{dupontPRL21,wangADVS23,ebrahimianSR23} and NiPS$_3$~\cite{kuoSR16,leePRB21} --- offer promising opportunities to explore BKT physics in the purely two-dimensional limit. Recent proposals for probing the BKT transition in van der Waals magnets involve coupling the magnetic layer to a heavy-metal lead with strong spin-orbit coupling.~\cite{troncosoPRL20,kimSCIP21,schwartzPRR22,schwartzPRB22} In these spintronics-based setups, magnons are injected by passing an electric current through the metal, which is converted into a spin current via the spin Hall effect. Conversely, spin currents in the magnet are converted into electric currents in a second metallic lead through the inverse spin Hall effect, allowing the magnetic order to be probed electrically. However, experimental probes can modify the very physics they seek to measure through back-action.~\cite{yuPRB82,epsteinPRL81} This raises the question of how coupling to the metal affects the magnet itself. The metal can mediate exchange interactions between the spins, act as a reservoir that introduces memory effects, and drive the magnet out of equilibrium through the injection of spin currents. The metal-mediated exchange can modify the nearest-neighbor XY coupling and also generate beyond-nearest neighbor interactions. For weak magnet-metal coupling in equilibrium, these corrections preserve the in-plane isotropy and are not expected to qualitatively alter the physics. However, the metal also introduces dissipation, a feature entirely absent from the static XY model.~\cite{osorioPRB24b,tserkovnyakPRL02,tserkovnyakPRB02} We focus on these dissipative effects at thermal equilibrium as an important step toward understanding the broader consequences of coupling to metallic leads.
\begin{figure}[t]
    \centering
    \includegraphics[width=0.42\textwidth]{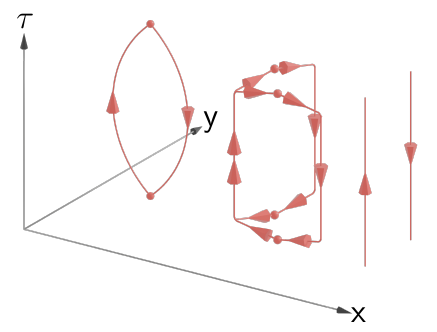}
    \caption{Vortex worldlines in (\(2+1\))-dimensional space-time. Red curves trace oriented vortex lines, representing the trajectories of vortices and antivortices. The arrows indicate the direction of vortex currents, with segments directed along positive (negative) imaginary time representing vortices (antivortices). Dots mark vortex-antivortex creation and annihilation events, while multiple arrows indicate overlapping vortices. Left: A vortex-antivortex pair is created and subsequently annihilated at the marked points. Center: Two overlapping vortices split into separate trajectories and annihilate with different antivortices. Right: A static vortex-antivortex pair.}
    \label{fig:vortex_worldlines}
\end{figure}

Dissipation couples the time slices and necessitates a dynamical description in ($2+1$) dimensions, allowing space-time defects beyond conventional vortices, which have been described in two distinct ways: as vortex loops~\cite{banksNPB77,savitPRB78,kleinertPLA82,Kleinert1989} or as vortices and warps~\cite{ajiPRL07,ajiPRB09,ajiPRB10}. In the former description (illustrated in Fig.~\ref{fig:vortex_worldlines}), vortex lines trace the trajectories of vortices and antivortices in ($2+1$)-dimensional space-time and form closed loops due to the vortex-number conservation. In the classical Coulomb-gas picture, these vortex lines run parallel to the time axis and close in periodic time, acting as static Coulomb charges. Beyond this static limit, however, a fundamentally different picture that includes more general space-time vortex configurations must be studied. In contrast to the vortex-loop description, Refs.~\onlinecite{ajiPRL07,ajiPRB09,ajiPRB10} identified two independent topological excitations in a dissipative XY action studied in the context of cuprate superconductors: the conventional vortices of the classical XY model and warps, which arise due to the dissipative dynamics. A connection between these two descriptions --- vortex loops and vortex-warps --- was suggested in the continuum limit,~\cite{ajiPRB10} but the use of continuum notation for integer-valued defect fields makes it difficult to enforce the integer constraints. A discrete lattice formulation that establishes this connection while preserving these constraints remains lacking.

Beyond the question of defining the defects at the lattice level, the proposed detection of BKT signatures requires a clear understanding of how the defects evolve across the phases in magnet-metal heterostructures, akin to the well-established picture of vortex-antivortex unbinding at the BKT transition. Various theoretical and computational techniques have been used to investigate the phase diagrams of dissipative XY models, including Monte Carlo simulations,~\cite{wernerJPSJ05,capriottiPRL05,sperstadPRB11,stiansenPRB12,zhuPRB15,zhuPRB16} RG analyses,~\cite{wagenblastPRL97b,tewariPRB05,tewariPRB06,tewariEPL06,houPRB16,vishwanathPRB04} and Ginzburg-Landau approaches~\cite{kampfPB88,wagenblastPRL97}. However, a general defect-based framework that provides a direct link between defect correlations and phase behavior remains missing. Studies of defect behavior~\cite{zhuPRB15,zhuPRB16,houPRB16,stiansenPRB12} have so far been limited to specific dissipative XY models, largely motivated by superconducting systems such as Josephson junction arrays and cuprates, where the form of dissipation may differ from that generated by the magnet-metal coupling.
\begin{figure}[t]
    \centering
    \includegraphics[width=0.42\textwidth]{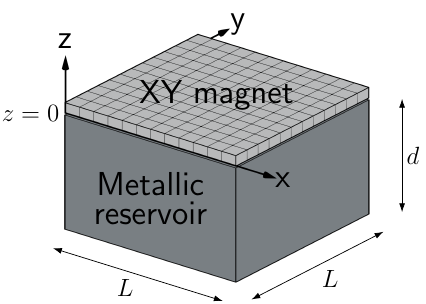}
    \caption{Model heterostructure consisting of an XY magnet coupled to a metallic reservoir. The entire system is at thermal equilibrium at temperature \(T\). Interfacial exchange couples the magnetic spins to the electronic spins in the metal.}
    \label{fig:metal_magnet}
\end{figure}

In this work, we consider a microscopic description of the full quantum system of an XY magnet coupled to a metallic reservoir (see Fig.~\ref{fig:metal_magnet}), with interfacial exchange acting across the entire magnetic layer.  This provides a simple setting for examining how coupling to a metallic environment modifies the equilibrium properties of the magnet. Even in the absence of spin-orbit coupling in the metal and at thermal equilibrium, a weak magnet-metal coupling modifies the classical XY description. In particular, we show that integrating out the metallic degrees of freedom generates an on-site Caldeira-Leggett dissipative term in the imaginary-time path integral. By on-site, we mean that it introduces an action cost for the U(1) phase differences between unequal times at the same site. This contrasts with bond dissipation, which instead penalizes unequal-time differences of the phase gradients and has been the subject of extensive study in the context of Josephson junction arrays~\cite{chakravartyPRL86,fisherPRB87,chakravartyPRB88,schonPRP90,kampfPB88,capriottiPRL05,tewariPRB05,tewariPRB06,stiansenPRB12}.

This form of dissipation leads to a diffusive spin-wave theory at low energies with a dynamical critical exponent \(z=2\). To focus on the defect behavior, we use the Villain approximation for this dissipative XY model, preserving the compactness of the phase as in the classical case. We show that the resulting theory possesses an integer gauge symmetry. The thermal boundary conditions require careful treatment, as the gauge fields need not be periodic and may instead acquire twists around the thermal circle. This introduces a subtlety: the Villain mapping does not necessarily preserve the imaginary-time translation invariance of the action, requiring a specific summation prescription for the subsequent analysis.

Defect configurations are characterized by nontrivial winding numbers that cannot be gauged away to recover spin-wave configurations with vanishing Villain fields. We show that the corresponding defects may be identified as space-time vortex loops. Any defect configuration may be expressed as an integer superposition of basis vortex loops, which we choose to be instant vortices and phase slips associated with every space-time site. The instant vortex is a vortex that appears for a time instant and disappears the next, while the phase slip corresponds to the phase at a single site advancing by \(2\p\) relative to its neighbors, causing a net winding around the imaginary-time circle. This establishes a connection between the vortex-loop description and the topological defects considered in Refs.~\onlinecite{ajiPRL07,ajiPRB09,ajiPRB10}, since phase slips were related to warps in the infrared limit~\cite{ajiPRB10}. However, in contrast to their independent treatment, we find that the {\em two defects remain coupled}. At first glance, this difference appears to be a consequence of enforcing strict integer constraints through lattice-level definitions, but this coupling cannot be neglected in the continuum theory because it is marginal under power counting. These results thus suggest that the decoupling of the defects in dissipative XY models may warrant further investigation.

We obtain a partition sum isolating the defect dynamics and establish a direct connection to physical observables by relating spin correlation functions to expectation values of defect operators. This provides a framework for an RG analysis of the phase behavior while keeping the focus on defects and understanding their interplay. We leave this analysis to future work, but examine one limiting case here: the closed-system limit of vanishing dissipation. In this limit, the proliferation of phase slips decouples the time slices, and each slice undergoes a BKT transition driven by the unbinding of instant vortex-antivortex pairs.

The paper is organized as follows. In Sec.~\ref{sec:dissipative_xy_model}, we formulate the magnet-metal system at thermal equilibrium as a Euclidean path integral. Integrating out the electronic bath yields an effective theory for the magnet spins, which reduces to the dissipative XY model in the easy-plane limit. In Sec.~\ref{sec:villain_formulation}, we briefly discuss the diffusive spin-wave theory before developing the Villain approximation as a gauge theory with extended temporal boundary conditions. In Sec.~\ref{sec:defect_sectors}, we identify winding numbers as the relevant gauge invariants for the defect theory, with elementary plaquette windings on the space-time lattice corresponding to vortex numbers and currents. This establishes vortex loops as the defects in the dissipative XY theory, for which the instant vortices and phase slips provide a non-redundant integer basis. In Sec.~\ref{sec:effective_theory_of_defects}, we isolate the defect dynamics in a partition sum over the instant vortices and phase slips and find their effects on the spin correlation functions. The results are discussed in Sec.~\ref{sec:discussion} and the conclusions and future outlook are presented in Sec.~\ref{sec:conclusion}.

\section{Dissipative XY model}
\label{sec:dissipative_xy_model}
We begin with the microscopic model for the setup in Fig.~\ref{fig:metal_magnet}, with the temperature of the entire heterostructure fixed at \(T\). The total Hamiltonian may be decomposed into three terms,
\begin{subequations}
\label{hamiltonian}
\begin{equation}
\tag{\ref{hamiltonian}}
\hat{H}_{\rm total}=\hat{H}_{\rm magnet}+\hat{H}_{\rm metal}+\hat{H}_{\rm c}\,.
\end{equation}
The magnetic layer is modeled as an easy-plane magnet on a square lattice with lattice constant $a$. The relevant degrees of freedom are the three-component spin fields \(\mathbf{S}_\br\), living on lattice sites $\br$ and constrained to the $xy$ plane by a large easy-plane anisotropy energy \(E_A\). The magnetic Hamiltonian therefore reads,
\begin{equation}
\label{hamiltonian:a}
\hat{H}_{\rm magnet}=-J\sum_{\braket{\br\br'}} \hat{\mathbf{S}}_{\br}\cdot\hat{\mathbf{S}}_{\br'}+E_A\sum_{\br}(\hat{\mathbf{S}}_{\br}\cdot\hat{z})^2\,,
\end{equation}
where \(\braket{\br\br'}\) denotes the sum over nearest neighbors, $J>0$ is the ferromagnetic exchange coupling, and $E_A>0$ is the easy-plane anisotropy energy.

The metallic layer is modeled as a generic non-interacting electron gas,
\begin{equation}
\label{hamiltonian:b}
\hat{H}_{\rm metal}=\int d^3{\bf x}\,{\hat\Psi}^\dag(\bx){\hat{\mathcal{H}}}{\hat\Psi}(\bx)\,,
\end{equation}
where \(\hat{\mathcal H}\) is a generic single-particle Hamiltonian represented by a \(2\times2\) matrix in spin space, and
\begin{equation}
\hat\Psi(\bx)=\left(\begin{array}{c}\hat\psi_{\uparrow}(\bx)\\\hat\psi_{\downarrow}(\bx)\end{array}\right)\nonumber
\end{equation}
is the two-component electron operator.

Finally, the two systems are coupled via exchange interaction,
\begin{equation}
\label{hamiltonian:c}
\hat{H}_{\rm c}=-\int d^3{\bf x}\sum_\br J_{\rm c}({\br}-{\bx})\hat{\mathbf{S}}_\br\cdot\hat{\mathbf{s}}({\bx})\,,
\end{equation}
\end{subequations}
where \(\hat{\bs}({\bx})=(1/2)\sum_{\sigma \sigma'}\hat{\psi}^{\dagger}_{\s}({\bx})\hat{\bta}_{\s\s'} \hat{\psi}_{\s'}({\bx})\) is the electron spin density operator at position \(\bx\), and $\hat{\bta}$ is the vector of Pauli matrices. We will eventually assume short-ranged interfacial exchange coupling $J_{\rm c}(\br-{\bx})=J_{\rm c}a^3\delta(\br-\bx)$.

\subsection{Integrating out the metal}
\label{sec:integrating_out_the_metal}
\begin{figure}[!htbp]
\centering
\includegraphics[scale=0.60861]{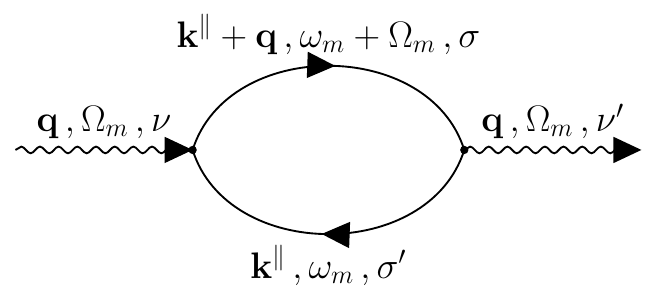}
\caption{One-loop diagram contributing to the effective spin action at second order in \(J_{\rm c}\). The solid lines denote electron propagators with spin indices \(\s,\s'\in\{\uparrow,\downarrow\}\), and the wavy external lines denote the spin fields with components \(\nu,\nu'\in\{x,y,z\}\).}
\label{bubble_diagram}
\end{figure}

Our focus is on the magnetic degrees of freedom, and the metal plays the role of a reservoir. One may thus integrate out the fast dynamics of the electrons and obtain an effective theory solely in terms of the spin variables. To perform this integration, we begin by formulating the above model using the coherent state path integral formalism. The microscopic partition function can be written as a functional integral over the fermionic fields, \(\psi_\s(\bx,\tau)\) and \(\bar\psi_\s(\bx,\tau)\), and the spin field \(\bS_\br(\tau)\),

\beq
\label{microscopic_path_integral}
\begin{multlined}
Z=\int\{d\psi_\s(\bx,\tau)\}\int\{d\bar\psi_\s(\bx,\tau)\}\\
\times \int \curly{d\bS_\br(\tau)\de\left(\bS^2_{\br}(\tau)-S^2\right)}e^{-S_{\rm total}}\,,
\end{multlined}
\eeq
where $S_{\rm total}=S_{\rm magnet}+S_{\rm metal}+S_{\rm c}$, and~\footnote{The hats on \(\hat{\mathcal H}\) and \(\hat{\bta}\) denote that they are matrices acting in the electron spin space. }
\begin{widetext}
\begin{align}
\label{smagnet}
S_{\rm magnet}&=\frac{1}{\hbar}\int_{0}^{\be \hbar}d\tau\curly{-\sum_\br\frac{\io \hbar S^{z}_\br(\tau)\round{S^{x}_\br(\tau)\dot S^{y}_\br(\tau)-S^{y}_\br(\tau)\dot S^{x}_\br(\tau)}}{S^2-(S^{z}_\br(\tau))^2}-J\sum_{\sang{\br\br'}}\bS_\br(\tau)\cdot\bS_{\br'}(\tau)+E_A\sum_{\br}(\bS_\br(\tau)\cdot\hat{z})^2}\,,\\
\label{smetal}
S_{\rm metal}&=\frac{1}{\hbar}\int_{0}^{\be \hbar}d\tau\int d^{3}\bx\,\bar\Psi(\bx,\tau)\left(\hbar\partial_\tau+\hat{\mathcal{H}}-\mu\right) \Psi(\bx,\tau)\,,\\
\label{scoupling}
S_{\rm c}&=-\frac{1}{2\hbar}\int_{0}^{\be \hbar}d\tau\int d^3\bx\sum_{\br}J_{\rm c}(\br-\bx)\bar\Psi(\bx,\tau)\left(\bS_\br(\tau)\cdot\hat{\bta}\right)\Psi(\bx,\tau)\,.
\end{align}
\end{widetext}
The spin angular momentum of the magnet is transferred into the metal in the form of spin currents at the \(z=0\) interface and is expected to be absorbed into the bulk in realistic heavy-metal layers such as Pt. We therefore take the limit of infinite metal thickness, \(d\to\infty\), allowing the spin currents to escape rather than return to the magnet. Integrating over the fermionic fields, we arrive at an effective action for the spin system in terms of the spin susceptibility obtained by evaluating the bubble diagram in Fig.~\ref{bubble_diagram}. The effective action reads $S_{\rm eff}=S_{\rm magnet}+S_{\rm bath}$, where \(S_{\rm bath}\) contains the Caldeira-Leggett dissipation~\cite{caldeiraANP83} to leading order in gradients,
\beq
\label{magnet_bath_action}
\begin{multlined}
S_{\rm bath}=\frac{ \p \al}{2(\beta\hbar)^2}\int_0^{\be \hbar} d\tau\,d\tau'\sum_{\br} \frac{|\bS_{\br}(\tau)-\bS_{\br}(\tau')|^2}{\sin^2 \square{\frac{ \pi}{\beta \hbar}(\tau-\tau')}}\,,
\end{multlined}
\eeq
where \(\al\) is the (dimensionless) strength of dissipation determined microscopically from the electronic spin susceptibility (see Appendix~\ref{sec:integrating_out_the_electron_bath} for details).

\subsection{The XY limit}
\label{sec:the_xy_limit}
The effective Matsubara action \(S_{\rm eff}\) contains two dynamical contributions: the Berry-phase term in Eq.~\eqref{smagnet} and the dissipative term proportional to $\al$ in Eq.~\eqref{magnet_bath_action}. We work in the semiclassical large-\(S\) limit, treating the spin fields as continuous variables. In the pure XY limit, where the easy-plane anisotropy $E_A\rightarrow\infty$, all terms involving $S^z$ vanish | including the Berry-phase term | so the dissipative term becomes the only term that couples different time slices. Consequently, for the isolated spin system (where $\al=0$), the ($2+1$)-dimensional quantum problem collapses into an ensemble of independent two-dimensional classical systems, each described by the original BKT theory~\cite{berezinskiiJETP71,kosterlitzJPC73}. With dissipation present, the full ($2+1$)-dimensional quantum problem must be retained.

If we parametrize the two-component spin fields in terms of the phase variables, i.e., \(\bS_\br(\tau)=S(\cos\f_\br(\tau),\sin\f_\br(\tau))\), we arrive at the following Matsubara action for the dissipative XY model,
\beq
\begin{multlined}
\label{dissipative_xy_action}
S_{\rm eff}=-\frac{JS^2}{\hbar}\int_0^{\be \hbar} d\tau\sum_{\sang{\br\br'}}\cos(\f_\br(\tau)-\f_{\br'}(\tau))\\
+\frac{ \p \al S^2}{(\beta\hbar)^2} \int_0^{\be \hbar} d\tau \, d \tau' \sum_{\br}\frac{1-\cos(\f_\br(\tau)-\f_\br(\tau'))}{\sin^2 \square{\frac{ \pi}{\beta \hbar}(\tau-\tau')}}\,.
\end{multlined}
\eeq
XY models with on-site dissipation have been discussed in Refs.~\onlinecite{wagenblastPRL97,tewariEPL06,wernerJPSJ05}, with a focus on their zero-temperature phases. We pursue an alternative defect-based analysis, valid at all temperatures, that transparently connects the defects to the phase behavior, following the route developed in Refs.~\onlinecite{ajiPRL07,ajiPRB09,ajiPRB10}. In these works, the singular part of the partition function was shown to factorize into two independent topological sectors, corresponding to vortices and warps. However, ambiguities remain in the definitions of the topological objects and the treatment of the integer nature of Villain fields. We clarify these ambiguities by defining our theory carefully on a space-time lattice. This approach leads to some deviations, which we address explicitly in the following sections.

\section{Villain formulation}
\label{sec:villain_formulation}
The dissipative XY action Eq.~\eqref{dissipative_xy_action} is highly nonlinear owing to the constraint \(|\bS_\br(\tau)|=S\), which makes a direct analytical treatment difficult. In this section, we bypass this difficulty by using the Villain approximation to obtain a tractable Euclidean path integral for the system.

\subsection{Spin-wave theory}
\label{sec:spin_wave_theory}
We begin by examining the spin-wave approximation. Assuming the phase fluctuations \(\f_{\br}(\tau)\) vary slowly on the scale of the lattice constant \(a\), the theory supports gapless spin-wave excitations with a finite lifetime. The corresponding action is derived by expanding Eq.~\eqref{dissipative_xy_action} up to second order in \(\f_{\br}(\tau)-\f_{\br'}(\tau)\) and \(\f_{\br}(\tau)-\f_{\br}(\tau')\). In this regime, the lattice differences may be replaced by continuous derivatives, and the spin-wave action becomes
\beq
\label{spin_wave_action}
S_{\rm SW}= \al S^2\sum_{\W_m,\bq}\f_{-\bq}(-\W_m)\left( |\W_m|+ Dq^2\right)\f_\bq(\W_m)\,,
\eeq
where \(D=J a^2/(2\alpha\hbar)\) is the spin-wave diffusion constant. Consistent with dissipative dynamics, the retarded propagator has a diffusive pole at \(\Omega=-\io Dq^2\), recovering the standard diffusion equation.

The full action Eq.~\eqref{dissipative_xy_action} is invariant under the local \(2\p\) shift,
\beq
\label{periodicity}
\f_\br(\tau)\to\f_\br(\tau) +2\pi \lambda_\br(\tau)\,,\ \ \ \lambda_\br(\tau) \in \mathbb{Z}\,.
\eeq
However, the spin-wave approximation in Eq.~\eqref{spin_wave_action} treats \(\f_{\br}(\tau)\) as a non-compact real field, rather than as an angular variable defined modulo \(2\p\). This failure to account for phase compactness omits essential physics, most notably in two dimensions, where the spin-wave approximation cannot explain the proliferation of vortices that drives the BKT phase transition.

\subsection{Villain action}
\label{sec:villain_action}
To extend the theory beyond the spin-wave regime, we employ the Villain approximation~\cite{villainJPF75}. This approach restores the discrete gauge structure of Eq.~\eqref{periodicity} within a quadratic framework by supplementing the spin-wave theory with integer-valued fields. The integer fields necessitate a discretized formulation. We therefore place the system on a space-time lattice \((\br,\tau)\) with an imaginary-time step \(\delta_\tau\), where \(\br=(x,y)\). A link is specified by \((\br,\tau,i)\), where \(i=x,y,\tau\) denotes the direction of the link emanating from the site \((\br,\tau)\).
\begin{figure}[t]
\centering
\includegraphics[width=0.4\textwidth]{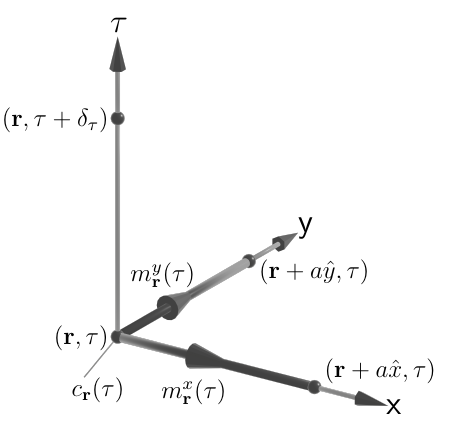}
\caption{Villain formulation of the \((2+1)\)-dimensional XY model. The original phase variables reside on the lattice sites, while the Villain fields, \( c_{\br}(\tau) \) and \( \bm_{\br}(\tau) \), are defined on the sites and links, respectively.}
\label{fig:villain_construction}
\end{figure}
In the Villain approximation, the cosine interactions in Eq.~\eqref{dissipative_xy_action} are replaced by a periodic Gaussian potential that preserves the $2\p$-rotational symmetry of the spin variables. Following Ref.~\onlinecite{villainJPF75}, the approximation proceeds by performing the replacement,
\beq
\label{standard_villain_replacement}
e^{\eta\cos \bDe\f_{\br}(\tau) } \rightarrow e^{\eta}\sum_{ \{\bm_{\br}(\tau)\} } e^{-\frac{\eta}{2}(\bDe\f_{\br}(\tau) -2\p  \bm_{\br}(\tau) )^2},
\eeq
where \(\bDe\f_\br(\tau) = (\f_{\br+a\hat{x}}(\tau)-\f_{\br}(\tau),\f_{\br+a\hat{y}}(\tau)-\f_{\br}(\tau))\) are the phase differences along the links connecting nearest-neighbor sites. To treat the time differences, we expand the action to quadratic order in \(\f_\br(\tau)-\f_\br(\tau')\), replace \(\f_{\br}(\tau) \rightarrow \f_{\br}(\tau) -2\p  c_{\br}(\tau) \) in the action, and sum over \( c_{\br}(\tau) \). The partition function within the Villain approximation then becomes
\beq
\label{villain_partition_function}
\begin{multlined}
Z_{\rm Villain}=\sum_{\{ c_{\br}(\tau) , \bm_{\br}(\tau) \}}\int\curly{d\f_{\br}(\tau) } e^{-S_{\rm Villain}}\,,
\end{multlined}
\eeq
where the Villain action reads
\beq
\label{villain_action}
    \begin{aligned}
        &S_{\rm Villain}= \frac{J S^2 \delta_\tau}{2 \hbar} \sum_{\br,\tau}\square{\bDe\f_{\br}(\tau) -2\p \bm_{\br}(\tau) }^2 \\
        &+\frac{ \p \al S^2\de_\tau^2}{2(\beta\hbar)^2}  \sum_{\br,\tau\tau'}\frac{\square{\f_\br(\tau)-2\p c_\br(\tau)-\f_\br(\tau')+2\p c_\br(\tau')}^2}{\sin^2 \square{\frac{ \pi}{\beta \hbar}(\tau-\tau')}}\,,
    \end{aligned}
\eeq
with the equal-time contribution in the dissipative term understood to vanish. The integer field \(\bm_{\br}(\tau)= (m^{x}_{\br}(\tau),m^{ y}_{\br}(\tau))\) has two components defined on the links \((\br,\tau,x)\) and \((\br,\tau,y)\), respectively, while \(c_{\br}(\tau)\) is an integer field living on the sites (see Fig.~\ref{fig:villain_construction}). Although the time-sector representation in Eq.~\eqref{villain_action} may appear unusual, it is only a way to impose the periodicity constraint of Eq.~\eqref{periodicity} explicitly. The relevant physical content is contained in the winding numbers introduced in Sec.~\ref{sec:defect_sectors}.

Unlike the spin-wave model, the Villain action allows large phase gradients by absorbing \(2\p\) jumps into the integer fields \(c_{\br}(\tau)\) and \(\bm_{\br}(\tau)\). The physical phase differences are
\beq
\label{covariant_derivatives}
\bDe \f_{\br}(\tau) - 2\p\bm_{\br}(\tau)\,,\ \ \ \De_\tau \f_{\br}(\tau) - 2\p\De_\tau c_{\br}(\tau)\,,
\eeq
which remain small even when the bare phase differences \(\bDe\f_{\br}(\tau)\) and \(\De_\tau \f_{\br}(\tau)\) contain \(2\p\) jumps, allowing the phase configuration \(\f_{\br}(\tau)\) itself to be singular.

\subsection{Discrete gauge theory}
\label{sec:discrete_gauge_theory}
The Villain fields provide a redundant description of the physical state. Specifically, the observable spin \(\bS_{\br}(\tau)\) and the action remain invariant under the transformations
\begin{equation}
\label{discrete_gauge_invariance}
\begin{aligned}
&\f_{\br}(\tau) \to \f_{\br}(\tau)+2\p \lambda_{\br}(\tau)\,,\\
&\bm_{\br}(\tau) \to \bm_{\br}(\tau)+\bDe \lambda_{\br}(\tau)\,,\\
&c_{\br}(\tau) \to c_{\br}(\tau)+\lambda_\br(\tau)+ \bar{\lambda}_\br\,,
\end{aligned}
\end{equation}
where \(\lambda_{\br}(\tau) \in \mathbb{Z}\), and \(\bar{\lambda}_\br\in \mathbb{Z}\) is independent of imaginary time~\footnote{The \(\bar{\lambda}_\br\) transformation causes \(\f_{\br}(\tau)-2\p c_{\br}(\tau)\) to be gauge-dependent.}. Thus, fields related by these discrete gauge transformations correspond to the same physical configuration. The phase differences in Eq.~\eqref{covariant_derivatives} remain unchanged by the transformations in Eq.~\eqref{discrete_gauge_invariance}, confirming that they are physical quantities. Consequently, performing an unrestricted integration over the real field \(\f_{\br}(\tau)\) and summing over the integer fields \(c_{\br}(\tau)\) and \(\bm_{\br}(\tau)\) in Eq.~\eqref{villain_partition_function} leads to an overcounting of states. To regularize the path integral, we must therefore restrict the formulation to physically distinct configurations. This is most naturally achieved by expressing the theory in terms of gauge-invariant variables rather than the bare fields. Before doing so, we first examine the imaginary-time boundary conditions.

\subsection{Boundary conditions in imaginary time}
\label{sec:boundary_conditions_in_imaginary_time}
The spin \(\bS_{\br}(\tau)\) is strictly periodic in imaginary time, satisfying \(\bS_{\br}(\tau+\be \hbar)=\bS_{\br}(\tau)\). However, the phase \(\f_{\br}(\tau)\) is less constrained and may shift by integer multiples of \(2\p\) as it winds around the imaginary-time circle. We show in Appendix~\ref{sec:boundary_conditions_in_imaginary_time_appendix} that enforcing the periodicity of the physical configuration allows for an extended set of boundary conditions on the Villain fields,
\beq
\label{twisted_boundary_conditions}
\begin{aligned}
    &\f_{\br}(\tau+\be \hbar)=\f_{\br}(\tau)+2\p \bar{\kappa}_{\br}\,,\\
    &\bm_{\br}(\tau+\be \hbar)=\bm_{\br}(\tau)+\bDe\bar{\kappa}_{\br}\, ,\\
    &c_{\br}(\tau+\be \hbar)=c_{\br}(\tau)\,,
\end{aligned}
\eeq
where \(\bar{\kappa}_{\br}\in \mathbb{Z}\) is time-independent. As shown in Sec.~\ref{sec:imaginary_time_circle_winding}, it has a direct physical interpretation: \(2\p \bar{\kappa}_{\br}\) is the net winding around the imaginary-time circle. Therefore, to ensure that no such physical configurations are omitted, the partition function in Eq.~\eqref{villain_partition_function} must include all possible boundary conditions parametrized by \(\bar{\kappa}_{\br}\).

\subsection{Time-translation invariance}
\label{sec:time_translation_invariance}
The Matsubara action in Eq.~\eqref{dissipative_xy_action} is invariant under arbitrary imaginary-time translation, and in particular, invariant under the transformation $\tau\rightarrow\tau+\de_\tau$. The Villain action $S_{\rm Villain}$, however, preserves this symmetry only for specific choices of the summation intervals for $\tau$ and $\tau'$ (see Appendix~\ref{sec:time_translation_invariance_appendix} for details). The general time-translation invariant Villain action in its Fourier-space form is given by
\beq
\label{villain_action_fourier}
    \begin{aligned}
        S_{\rm Villain}&= \sum_{\bq, \W_m}\biggl(\frac{J S^2 }{2 \hbar}|a\bh_{\bq}\f^{(p)}_{\bq}(\W_m)-2\p\bm^{(p)}_{\bq}(\W_m)|^2 \\
        &\qquad+\al S^2 K(\W_m) |\f^{(p)}_{\bq}(\W_m)-2\p c^{(p)}_{\bq}(\W_m) |^2\biggr)\\
        &\qquad+  \xi \al S^2   \sum_{\bq}|\bar{\kappa}_\bq|^2\,,
    \end{aligned}
\eeq
where the dependence on the specific choice of the summation intervals is fully encapsulated in the real parameter $\xi$, defined by
\beq
     \xi=\frac{2\p^3 \de_\tau^2}{(\be \hbar)^4}\sum_{\tau,\tau'}\frac{(\tau-\tau')^2}{\sin^2 \square{\frac{ \pi}{\beta \hbar}(\tau-\tau')}}\,.
\eeq
Here, the superscript \((p)\) indicates the time-periodic part of the corresponding field, \(K(\W_m)=\bigl(|\W_m|-\allowbreak(\de_\tau \W_m^2)/2\p\bigr)\) is the dissipative kernel in frequency space, and \(\bh_{\bq}=((e^{\io a q^x}-1),(e^{\io a q^y}-1))/a\) is the Fourier transform of the spatial gradient.

Out of the choices for the summation intervals allowed by time-translation invariance, we will choose one that minimizes $\xi$. We make this choice because this requirement maximizes the contributions of configurations with nonzero \(\bar{\kappa}_{\br}\) to the path integral, potentially maximizing the deviations from the spin-wave physics. The ``relative-time prescription,'' in which \(u=\tau'-\tau\) is summed over the interval \(\mathcal U=\left\{u=n\delta_\tau:-\beta\hbar/2\le u<\beta\hbar/2\right\}\), satisfies this requirement. The corresponding real-space action finally becomes
\beq
\label{villain_action_relative_time_sum}
    \begin{aligned}
        &S_{\rm Villain}= \frac{J S^2 \delta_\tau}{2 \hbar} \sum_{\br,\tau}\square{\bDe\f_{\br}(\tau) -2\p \bm_{\br}(\tau) }^2 \\
        &+\frac{ \p \al S^2\de_\tau^2}{2(\beta\hbar)^2}  \sum_{\br,\tau}\sum_{u \in \mathcal{U}}\\
        &\times \frac{\square{\f_\br(\tau)-2\p c_\br(\tau)-\f_\br(\tau+u)+2\p c_\br(\tau+u)}^2}{\sin^2 \round{\frac{ \pi u}{\beta \hbar}}}\,.
    \end{aligned}
\eeq
The summation interval for \(\tau\) is left unspecified, since the corresponding summand is periodic in \(\tau\), so the result is independent of this choice.

\section{Defect sectors}
\label{sec:defect_sectors}
\begin{figure}[t]
\includegraphics[width=0.4\textwidth]{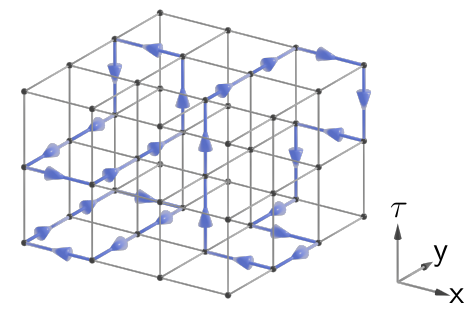}
\caption{Example space-time loops along which winding numbers may be calculated. The blue links indicate the paths of the loops, and the arrows indicate their orientations.}
\label{fig:example_loops}
\end{figure}

In this section, we construct a set of gauge-invariant quantities by considering winding numbers on closed space-time loops: examples are illustrated in Fig.~\ref{fig:example_loops}. These winding numbers provide the gauge-invariant description motivated in Sec.~\ref{sec:discrete_gauge_theory}, organizing the physically distinct configurations that remain after the gauge freedom of the Villain fields has been removed.

\subsection{Winding numbers}
\label{sec:winding_numbers}
For a closed loop \(\Gamma\), the winding number \(w_{\Gamma}\) is obtained by taking the oriented sum of the physical phase differences in Eq.~\eqref{covariant_derivatives} along the links \(\ell^{i}\), with \(i=x,y,\tau\), that form \(\Gamma\):

\beq
\label{winding_formula}
\begin{aligned}
w_\Gamma
=
&\sum_{\ell^{x}\in\Gamma}
s_{\ell^x}(\Delta_x\f_{\br}(\tau)-2\pi m_{\br}^x(\tau))
\\
+
&\sum_{\ell^{y}\in\Gamma}
s_{\ell^y}(\Delta_y\f_{\br}(\tau)-2\pi m_{\br}^y(\tau))\\
+
&\sum_{\ell^{\tau}\in\Gamma}
s_{\ell^{\tau}}(\Delta_\tau\f_{\br}(\tau)-2\pi\Delta_\tau c_{\br}(\tau))\,.
\end{aligned}
\eeq
Here, \(s_{\ell^{x}}=+1\) when the loop traverses the link \(\ell^{x}\) along \(+\hat{x}\), and \(s_{\ell^{x}}=-1\) when it traverses the same link along \(-\hat{x}\). The same convention applies to \(\ell^{y}\)-links and \(\ell^{\tau}\)-links on \(\Gamma\), with \(+\tau\) denoting increasing imaginary time. The full set of winding numbers partitions the configuration space into distinct sectors, with each sector containing configurations that have the same windings on all closed space-time loops. Configurations with nonzero winding numbers will be referred to as defect configurations. Geometrically, this description allows one to explicitly track the vortex lines~\cite{Kleinert1989}: each continuous vortex line induces a $\pm 2\p$ winding along all the closed loops it pierces, with the sign depending on the orientation of the line with respect to the loops.
\begin{figure}[t]
\makebox[0.8\columnwidth][c]{\includegraphics{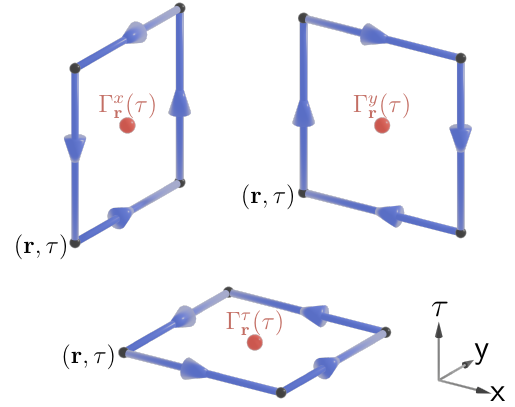}}
\caption{Elementary plaquettes. There are three plaquettes associated with each space-time site \((\br,\tau)\), denoted by \(\Gamma^{i}_{\br}(\tau)\) with \(i=x,y,\tau\). The black dots denote sites of the original lattice, while the red dots denote dual-lattice links located at the centers of these plaquettes. The vortex density \(n_{\br}(\tau)\) and vortex-current components \(\bJ_{\br}(\tau)\) are defined on these dual-lattice links.}
\label{fig:plaquettes}
\end{figure}

Since the winding along an arbitrary macroscopic loop is the algebraic sum of the windings around its enclosed constituent loops, the defect sectors can be characterized by the windings on the elementary plaquettes, \(\Gamma^{i}_\br(\tau)\),  where \(i=x,y,\tau\), shown in Fig.~\ref{fig:plaquettes}. These elementary plaquettes are naturally associated with links on the dual lattice. Their windings define the spatial vortex density \(n_{\br}(\tau)\) and the vortex current \(\bJ_{\br}(\tau)\),
\begin{equation}
\label{vortex_current_definitions}
n_{\br}(\tau)=\frac{1}{2\p}w_{\Gamma^{\tau}_\br(\tau)}\,,\ \ \bJ_{\br}(\tau)=\frac{1}{2\p}\round{w_{\Gamma^{x}_\br(\tau)},w_{\Gamma^{y}_\br(\tau)}}\,.
\end{equation}

\begin{figure}[!htbp]
\includegraphics[width=0.45\textwidth]{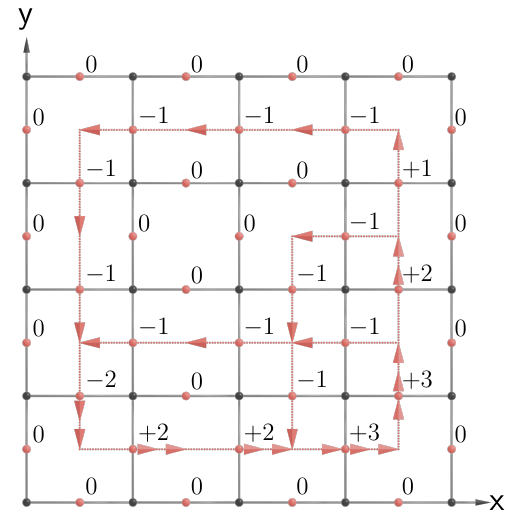}
\caption{Schematic illustration of how vortex currents encode vortex lines. For visual clarity, we show a time slice \(\tau=\tau_0\) of the full \((2+1)\)-dimensional space-time lattice and display only vortex-line segments lying within this slice, with \(n_{\br}(\tau)=0\). The red dotted curves denote vortex-line segments, with multiple arrows indicating more than one vortex line, and the red dots denote the dual-lattice links associated with the plaquettes \(\Gamma^{x}_{\br}(\tau_0)\) and \(\Gamma^{y}_{\br}(\tau_0)\). The integers shown on the dual-lattice links are the vortex-current components \(J^{x}_{\br}(\tau_0)\) and \(J^{y}_{\br}(\tau_0)\), which count the net number of vortex-line segments piercing the corresponding plaquettes. On this slice, the continuity equation in Eq.~\eqref{discrete_continuity_equation} reduces to \(\bDe\cdot\bJ_{\br}(\tau_0)=0\), so the integer currents have zero lattice divergence. In the full space-time lattice, this description is supplemented by \(n_{\br}(\tau)\), which counts vortex-line segments piercing the plaquettes \(\Gamma^{\tau}_{\br}(\tau)\).}
\label{fig:example_vortex_loops}
\end{figure}

The fields \(n_{\br}(\tau)\) and \(\bJ_{\br}(\tau)\) live on the dual lattice links and track vortex-line paths by counting the net number of vortex lines piercing each corresponding plaquette \(\Gamma^{i}_{\br}(\tau)\) (see Fig.~\ref{fig:example_vortex_loops}). By evaluating the sum in Eq.~\eqref{winding_formula}, we find that these windings may be expressed purely in terms of the Villain fields \(c_{\br}(\tau)\) and \(\bm_\br(\tau)\):
\begin{equation}
\begin{aligned}
\label{winding_equations}
&n_{\br}(\tau)=\De_y m_\br^{x}(\tau)-\De_x m_\br^{y}(\tau)\,,\\
&\bJ_{\br}(\tau)=\begin{pmatrix} \De_\tau m^{y}_{\br}(\tau)-\De_y\De_\tau c_\br(\tau) \\ -\De_\tau m^{x}_{\br}(\tau)+\De_x \De_\tau c_\br(\tau) \end{pmatrix}\,.
\end{aligned}
\end{equation}

The vortex density and the current obey the discrete continuity equation,
\beq
\label{discrete_continuity_equation}
\De_\tau n_{\br}(\tau)+\bDe\cdot \bJ_{\br}(\tau)=0\,,
\eeq
which expresses the conservation of the vortex number: vortex lines cannot begin or end in the bulk. They must therefore either form closed loops in space-time or reach the spatial boundary. In the latter case, the segment closing the vortex loop is confined to the boundary and omitted when classifying the bulk defects.

\subsection{Imaginary-time circle winding}
\label{sec:imaginary_time_circle_winding}
In the preceding sections, we introduced \(\bar{\kappa}_{\br}\) through the boundary conditions and maximized its contribution to the partition function. Here, we clarify its full physical significance in the language of the winding sectors. Let \(\bar{\Gamma}_{\br}\) denote a closed loop that wraps around the imaginary-time direction at spatial site \(\br\). Then using Eq.~\eqref{winding_formula} and the extended boundary conditions in Eq.~\eqref{twisted_boundary_conditions}, we obtain
\beq
\label{global_winding_kappa}
    w_{\bar{\Gamma}_{\br}}=2\p \bar{\kappa}_{\br}\,.
\eeq
Thus, \(\bar{\kappa}_{\br}\) is a gauge-invariant quantity defined non-locally through the winding around the imaginary-time circle. Restricting to strictly periodic boundary conditions would have excluded these configurations and their associated physics.

This problem has a direct interpretation in the vortex-loop language. Since \(\bJ_{\br}(\tau)\) is defined using a time-difference operator in Eq.~\eqref{winding_equations}, its sum over a period of width \(\be\hbar\) would vanish under strictly periodic boundary conditions, leading to an additional constraint. However, we get
\beq
\label{global_winding_formula}
\sum_{\tau=0}^{\be \hbar-\de_\tau}\bJ_{\br}(\tau)=\begin{pmatrix}
    \De_y \bar{\kappa}_{\br}\\-\De_x \bar{\kappa}_{\br}
\end{pmatrix} \,,
\eeq
so the zero-time-average constraint is removed when summing over all \(\bar{\kappa}_{\br}\) in Eq.~\eqref{villain_partition_function}. In summary, the defect sectors of the \((2+1)\)-dimensional XY model are constituted by all bulk vortex-loop configurations, with no additional constraint.

\subsection{Instant vortices and phase slips}
\label{sec:instant_vortices_and_phase_slips}

Although the fields \(n_{\br}(\tau)\) and \(\bJ_{\br}(\tau)\) divide the configuration space into discrete sectors, with gauge-equivalent configurations belonging to the same sector, the local constraint~\eqref{discrete_continuity_equation} still makes the defect structure difficult to analyze directly. The Villain fields, \(c_{\br}(\tau)\) and \(\bm_{\br}(\tau)\), on the other hand, are unconstrained but gauge-redundant. In this section, we therefore construct an equivalent description of the winding sectors in terms of integer fields that are both unconstrained and non-redundant.

\begin{figure}[t]
  \centering
  \makebox[0.8\linewidth][c]{%
    \begin{tabular}[b]{@{}c@{}}
      \includegraphics{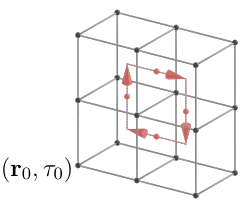}\\
      (a) Type-I
    \end{tabular}%
    \begin{tabular}[b]{@{}c@{}}
      \includegraphics{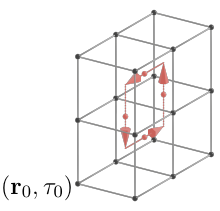}\\
      (b) Type-II
    \end{tabular}%
  }
  \begin{tabular}[b]{@{}c@{}}
    \includegraphics{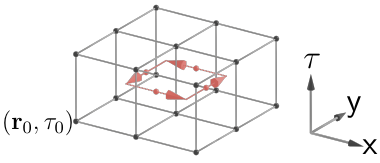}\\
    (c) Phase slip
  \end{tabular}
  \begin{tabular}[b]{@{}c@{}}
    \includegraphics{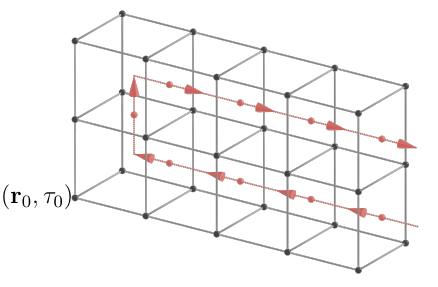}\\
    (d) Instant vortex
  \end{tabular}
  \caption{Vortex loops used to construct a general winding configuration. As in the previous figures, black dots denote sites of the original lattice, red dotted curves denote vortex loops, and red dots denote the links of the dual lattice. For clarity, the dual-lattice links with no vortex lines passing through them have been omitted. Panels (a) and (b) show vortex loops I and II, respectively, each corresponding to a vortex-antivortex pair separated by one lattice spacing \(a\). Panel (c) shows the vortex-loop configuration associated with a localized phase slip. Panel (d) shows an instant vortex, represented by a vortex loop extending to spatial infinity in the \(\hat{x}\)-direction.}
  \label{fig:basis_vortex_loops}
\end{figure}

In the vortex-loop language, any allowed vortex-loop configuration may be written as an integer superposition of elementary vortex loops. The three elementary vortex loops associated with a given space-time site \((\br_0,\tau_0)\) are shown in panels (a), (b) and (c) of Fig.~\ref{fig:basis_vortex_loops}. Because these elementary vortex loops are closed, each one separately satisfies Eq.~\eqref{discrete_continuity_equation}, and any integer superposition of them does as well. Two of these loops (types I and II) extend along the time direction and describe the short-lived creation and annihilation of a vortex-antivortex pair between neighboring time slices. For type-I and type-II loops based at \((\br_0,\tau_0)\), the vortex density and currents are given by~\footnote{For any function \(f(\tau)\), we define \(\tilde{f}(\tau)\) as \(\tilde{f}(\tau)= \sum_{n\in\mathbb Z} f(\tau-n\be \hbar)\).}
\begin{equation}
\label{vortex_current_type_I}
\begin{aligned}
n^{(\rm I)}_{\br;\br_0}(\tau;\tau_0)&=\De_x \de_{\br \br_0+a\hat{x}}\tilde{\de}_{\tau \tau_0+\de_\tau}\,,\\
\bJ^{(\rm I)}_{\br;\br_0}(\tau;\tau_0)&=\begin{pmatrix}
    -\De_{\tau}\de_{\br \br_0+a\hat{x}}\tilde{\de}_{\tau \tau_0+\de_\tau}\\
    0
\end{pmatrix}\,,
\end{aligned}
\end{equation}
and
\begin{equation}
\label{vortex_current_type_II}
\begin{aligned}
n^{(\rm II)}_{\br;\br_0}(\tau;\tau_0)&=-\De_y \de_{\br \br_0+a\hat{y}}\tilde{\de}_{\tau \tau_0+\de_\tau}\,,\\
\bJ^{(\rm II)}_{\br;\br_0}(\tau;\tau_0)&=\begin{pmatrix}
    0\\
    \De_{\tau}\de_{\br \br_0+a\hat{y}}\tilde{\de}_{\tau \tau_0+\de_\tau}
\end{pmatrix}\,.
\end{aligned}
\end{equation}
The third elementary vortex loop is localized at a single time slice and pierces four adjacent temporal plaquettes (those spanning two spatial and two temporal links). As we show at the end of this section, this event may be pictured as the phase at a site advancing by \(2\pi\) relative to its neighbors over one time step \(\de_\tau\). In the language of Ref.~\onlinecite{ajiPRB10}, such a \(2\pi\) change of the phase difference is a phase slip, and we adopt this terminology. For a phase slip at the site \((\br_0,\tau_0)\), the vortex density and currents are
\beq
\label{vortex_current_phase_slip}
\begin{aligned}
n^{(ps)}_{\br;\br_0}(\tau;\tau_0)&=0\,,\\
\bJ_{ \br;\br_0}^{(ps)}(\tau;\tau_0)&=\begin{pmatrix}
    \De_y \de_{\br \br_0+a\hat{x}+a\hat{y} }\tilde{\de}_{\tau \tau_0}\\
    -\De_x \de_{\br \br_0+a\hat{x}+a\hat{y}}\tilde{\de}_{\tau \tau_0}
\end{pmatrix}\,.
\end{aligned}
\eeq
Unlike the type-I and type-II vortex loops, the phase slip produces a net \(2\p\) winding around the imaginary-time circle at the site \(\br_0+a\hat{x}+a\hat{y}\), independently of \(\tau_0\), as per Eq.~\eqref{global_winding_formula},
\beq
\label{global_winding_phase_slip}
    \bar{\kappa}^{(ps)}_{\br;\br_0}(\tau_0)=\de_{\br \br_0+a\hat{x}+a\hat{y}}\,.
\eeq

\begin{figure}[t]
  \centering

  \begin{tabular}[b]{@{}c@{}}
    \includegraphics{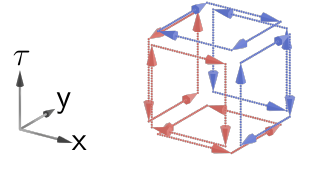} \\
    (a) Zero winding from elementary vortex loops
  \end{tabular}

  \makebox[\linewidth][c]{\begin{tabular}[b]{@{}c@{}}
    \includegraphics[width=0.21\textwidth]{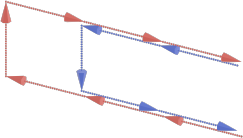}\\
    (b) Type-I
  \end{tabular}
  \begin{tabular}[b]{@{}c@{}}
    \includegraphics[width=0.21\textwidth]{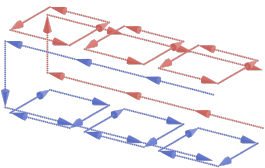}\\
    (c) Type-II
  \end{tabular}
  }
  \begin{tabular}[b]{@{}c@{}}
    \includegraphics{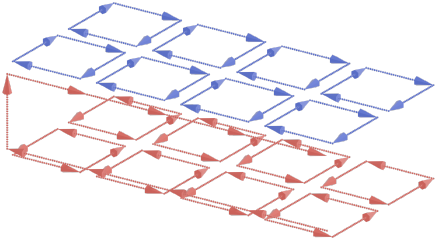} \\
    (d) Alternative instant vortex in \(\hat{y}\)-direction
  \end{tabular}
\caption{Superpositions of vortex loops. The lattice sites are omitted for clarity, and the vortex lines are offset and made smaller to make their superpositions visible. Red dotted curves denote vortex loops, as in the previous figures. Blue dotted curves also denote vortex loops, but with the opposite orientation to the corresponding building blocks shown in Fig.~\ref{fig:basis_vortex_loops}, and therefore carry negative winding. Panel (a) shows the redundancy among vortex loops I and II and the phase-slip configurations. Panels (b) and (c) show how the elementary vortex loops of type I and type II, respectively, can be constructed from instant vortices and phase slips. Panel (d) shows that an instant vortex whose vortex loop extends in the \(\hat{y}\)-direction can be constructed by composing an instant vortex at the site \((\br_0,\tau_0)\) with phase slips in the quadrant \(x\geq x_0, y\geq y_0\) on the two adjacent time slices \(\tau=\tau_0\) and \(\tau=\tau_0+\delta_\tau\).}
  \label{fig:superposition_of_vortex_loops}
\end{figure}

This representation, however, is over-complete: certain combinations of the elementary loops carry no net winding. For example, when two phase slips together with four vortex-antivortex loops form the boundary of a space-time cube, they contribute zero net vortex current, as illustrated in Fig.~\ref{fig:superposition_of_vortex_loops}(a).

To remove this over-completeness, we define the instant vortex. It can be viewed as a vortex-antivortex pair where the antivortex has been pushed to the spatial boundary, as shown in Fig.~\ref{fig:basis_vortex_loops}(d). Its vortex density and vortex current are given by
\beq
\label{vortex_current_instant_vortex}
\begin{aligned}
&n_{ \br;\br_0}^{(v)}(\tau;\tau_0)=\de_{\br \br_0}\tilde{\de}_{\tau \tau_0+\de_\tau}\,,\\
&\bJ_{ \br;\br_0}^{(v)}(\tau;\tau_0)=\begin{pmatrix}
    - \Theta\left(x-x_0\right)\left(\De_{\tau}\tilde{\de}_{\tau \tau_0+\de_\tau}\right)\de_{y y_0}\\
    0
\end{pmatrix}\,,
\end{aligned}
\eeq
where \(\Theta(x)\) is the Heaviside step function, defined by \(\Theta(x)=1\) for \(x>0\) and zero otherwise. Together, the instant vortices and phase slips defined above provide a linearly independent basis for the vortex-loop configurations. A general defect configuration can be uniquely described in terms of the instant-vortex numbers \(\rho_{\br_0}(\tau_0)\) and phase-slip numbers \(\sigma_{ \br_0}(\tau_0)\) at every site \((\br_0,\tau_0)\):
\beq
\label{general_topological_config}
\begin{aligned}
&n_{\br}(\tau)=\sum_{\br_0,\tau_0}\rho_{\br_0}(\tau_0)n^{(v)}_{\br;\br_0}(\tau;\tau_0)\,,\\
&\bJ_{\br}(\tau)=\sum_{\br_0,\tau_0}\rho_{\br_0}(\tau_0)\bJ^{(v)}_{\br;\br_0}(\tau;\tau_0)\\
&\qquad\qquad\qquad+\sum_{\br_0,\tau_0}\sigma_{\br_0}(\tau_0)\bJ^{(ps)}_{\br;\br_0}(\tau;\tau_0)\,.
\end{aligned}
\eeq
The completeness of this basis can be seen geometrically. The elementary vortex loop of type I is obtained by combining an instant vortex at the site \(\br_0\) with a neighboring instant antivortex at the site \(\br_0+a\hat{x}\),  as illustrated in Fig.~\ref{fig:superposition_of_vortex_loops}(b). Similarly, Fig.~\ref{fig:superposition_of_vortex_loops}(c) shows that an elementary vortex loop of type II at the site \(\br_0\) can be constructed by superposing an instant vortex at the site \(\br_0+a\hat{y}\), a neighboring instant antivortex at the site \(\br_0\), and phase slips on the sites \(x\geq x_0, y= y_0\) with opposite orientations on two adjacent time slices \(\tau=\tau_0\) and \(\tau=\tau_0+\delta_\tau\). This construction leaves an additional vortex loop at the boundary, which does not contribute to bulk windings and therefore belongs to the zero-winding sector. A phase slip is itself an elementary vortex-loop configuration. Since arbitrary vortex loops can be decomposed into phase slips and vortex loops of types I and II, instant vortices and phase slips form a complete basis for the vortex-loop configurations.

While the vortices are well-studied in the static XY model and known to cause non-analytic behavior of the two-dimensional partition function, this construction shows that accounting for phase slips is required for a complete description of the \((2+1)\)-dimensional path integral.

Finally, we obtain the Villain representation of these defects by treating the winding equations in Eq.~\eqref{winding_equations} as lattice difference equations. These equations do not determine the Villain fields uniquely, as two configurations related by the gauge transformation~\eqref{discrete_gauge_invariance} have the same winding numbers. We use this freedom to set \(c_\br(\tau)=0\). In this gauge, the Villain representations of the phase slip and the instant vortex localized at \((\br_0,\tau_0)\) are given by~\footnote{According to our earlier definition, \(\tilde{\Theta}(\tau)= \sum_{n\in\mathbb Z} \Theta(\tau-n\be \hbar)\), but this sum is divergent. This divergence is, however, contained in a \(\tau\)-independent constant that can be removed using the residual gauge freedom (see Appendix~\ref{sec:derivation_of_the_defect_action}).}
\begin{subequations}
\begin{align}
    \label{villain_rep_ps}
    \bm^{(ps)}_{\br;\br_0}(\tau;\tau_0) &= \begin{pmatrix}\tilde{\Theta}(\tau-\tau_0)\De_x\de_{\br \br_0+a\hat{x}+a\hat{y}}\\
    \tilde{\Theta}(\tau-\tau_0)\De_y\de_{\br \br_0+a\hat{x}+a\hat{y}}\end{pmatrix}\,,  \\
    \label{villain_rep_vortex}
    \bm^{(v)}_{\br;\br_0}(\tau;\tau_0)&=\begin{pmatrix}
        0\\-\Theta(x-x_0)\tilde{\de}_{\tau \tau_0+\de_\tau} \de_{y y_0}
    \end{pmatrix} \,.
\end{align}
\end{subequations}
For \(\tau\geq\tau_0+\de_\tau\), Eq.~\eqref{villain_rep_ps} shifts \(\bm_{\br}(\tau)\) by \(\pm1\) on the four links attached to the site \(\br_0+a\hat{x}+a\hat{y}\).
Since the physical phase differences [see Eq.~\eqref{covariant_derivatives}] should remain small, the phase at this site advances by \(2\p\) relative to its neighbors between \(\tau_0\) and \(\tau_0+\de_\tau\), confirming the interpretation of the phase slip given earlier.

A general Villain configuration that retains all the defect sectors without overcounting can thus be written as
\beq
\begin{aligned}
\label{general_villain_config}
    &c_\br(\tau)=0\,,\\
    &\bm_\br(\tau)=\sum_{\br_0,\tau_0}\rho_{\br_0}(\tau_0)\bm^{(v)}_{\br;\br_0}(\tau;\tau_0)\\
    &\qquad\qquad\qquad+\sum_{\br_0,\tau_0}\sigma_{\br_0}(\tau_0)\bm^{(ps)}_{\br;\br_0}(\tau;\tau_0)\,.
\end{aligned}
\eeq
These representations were previously obtained in Ref.~\onlinecite{ajiPRB10}, where the phase slips and the instant vortices were labeled as longitudinal and transverse configurations of the vector field \(\bm_\br(\tau)\), respectively. We note, however, that the instant-vortex field is not strictly transverse, as its discrete divergence does not vanish.

\section{Effective theory of defects}
\label{sec:effective_theory_of_defects}

\subsection{Defect action}
\label{sec:defect_action}
Having identified a non-redundant parametrization of the defect sectors in terms of the instant-vortex numbers \(\rho_{\br}(\tau)\) and phase-slip numbers \(\sigma_{\br}(\tau)\), the task now is to determine how these defects interact and shape the phase behavior of the system.

This information may be encoded in a partition sum over the instant-vortex and phase-slip numbers,
\beq
\label{defect_partition_sum}
Z_{\rm defect}=\sum_{\{\rho_{\br}(\tau),\sigma_{\br}(\tau)\}}e^{-S_{\rm defect}}\,,
\eeq
where \(S_{\rm defect}\) is the effective action for the defect numbers. To derive this action, we choose the gauge \(c_{\br}(\tau)=0\) and perform the Gaussian integration over the periodic part of the phase field \(\f^{(p)}_{\br}(\tau)\) in Eq.~\eqref{villain_partition_function}  (see Appendix~\ref{sec:derivation_of_the_defect_action}). This gives
\beq
\label{gauge_fixed_effective_action}
\begin{aligned}
&Z_{\rm Villain}=Z_{\rm SW}\sum_{\{\bm_{ \br}(\tau)\}}\exp\Biggl\{ -\frac{2\p^2 J S^2}{\hbar }\\
&\quad\times\sum_{\W_m,\bq}\square{|\bm^{(p)}_{\bq}(\W_m)|^2-\frac{  D   |\bh_{-\bq}\cdot \bm^{(p)}_{\bq}(\W_m)|^2}{K(\W_m) + D |\bh_{\bq}|^2}}\\
&\quad-\xi \al S^2 \sum_{\bq}|\bar{\kappa}_\bq|^2\Biggr\}\,,
\end{aligned}
\eeq
where \(Z_{\rm SW}\) is the spin-wave path integral. Since the spin-wave sector \(Z_{\rm SW}\) is non-singular, the phase behavior is governed by the singular part of the remaining partition sum.

A general Villain configuration in the gauge \(c_{\br}(\tau)=0\) was obtained in Eq.~\eqref{general_villain_config} in terms of the defect numbers \(\rho_{\br}(\tau)\) and \(\sigma_{\br}(\tau)\). Since this fixed-gauge configuration gives one representative for each winding sector,~\footnote{The exponent in Eq.~\eqref{gauge_fixed_effective_action} depends only on the winding sector, as shown in Appendix~\ref{sec:derivation_of_the_defect_action}. Configurations with the same winding therefore give the same weight, and their multiplicity contributes only a sector-independent normalization. Thus one representative of each winding sector, characterized by \(\rho_{\br}(\tau)\) and \(\sigma_{\br}(\tau)\), is sufficient.} inserting it into Eq.~\eqref{gauge_fixed_effective_action} converts the sum over \(\bm_{\br}(\tau)\) into a sum over \(\rho_{\br}(\tau)\) and \(\sigma_{\br}(\tau)\), giving the defect action appearing in Eq.~\eqref{defect_partition_sum},~\footnote{The Fourier components no longer carry the superscript \((p)\), since the gauge-invariant fields \(\rho_{\br}(\tau)\) and \(\sigma_{\br}(\tau)\) are already periodic.}
\beq
\label{defect_action}
\begin{aligned}
&S_{\rm defect} = \frac{2\p^2 J S^2}{\hbar}\sum_{\W_m,\bq}  \begin{pmatrix} \rho_{-\bq}(-\W_m) & \sigma_{-\bq}(-\W_m) \end{pmatrix}\\
&\times \begin{pmatrix}
\mathcal{M}_{\rho \rho}(\bq, \W_m) & \mathcal{M}_{\rho \sigma}(\bq, \W_m)\\
\mathcal{M}_{\sigma \rho}(\bq, \W_m) & \mathcal{M}_{\sigma \sigma}(\bq, \W_m)
\end{pmatrix}   \begin{pmatrix} \rho_{\bq}(\W_m) \\ \sigma_{\bq}(\W_m) \end{pmatrix}\,,
\end{aligned}
\eeq
where the matrix components are given by
\beq
\nonumber
\begin{aligned}
\mathcal{M}_{\rho \rho}(\bq, \W_m) &= \frac{K(\W_m)+ D |h_{\bq}^{x}|^2} {  a^2|h_{\bq}^{x}|^2\left( K(\W_m) + D |\bh_{\bq}|^2 \right)}\,, \\
\mathcal{M}_{\rho \sigma}(\bq, \W_m)&=\mathcal{M}^{*}_{\sigma \rho}(\bq, \W_m) \\
&= \frac{  h_{-\bq}^{y}K(\W_m)(1-\de_{\W_m 0})} { \de_{\tau}g(-\W_m) h^{x}_{\bq}\left( K(\W_m) + D |\bh_{\bq}|^2 \right)}\,,\\
\mathcal{M}_{\sigma \sigma}(\bq, \W_m) &= \frac{  a^2|\bh_{\bq}|^2 K(\W_m)(1-\de_{\W_m 0})} { \de_\tau^2|g(\W_m)|^2\left( K(\W_m)+ D |\bh_{\bq}|^2 \right)} \\
&\quad +  \frac{  \xi a^2 \be \hbar\delta_{\W_m 0}}{ 4\p^2D\de_\tau^2 }\,,
\end{aligned}
\eeq
and \(g(\Omega_m)=(e^{-\io  \Omega_m \de_\tau}-1)/\de_\tau \) is the Fourier transform of the lattice time derivative.

The action Eq.~\eqref{defect_action} contains two coupled degrees of freedom, the instant vortices $\rho$ and the phase slips $\s$. Note that in the large-\(D\) regime (i.e., the regime of very weak dissipation $\al\ll1$), the Coulomb interaction between the instant vortices is retained, i.e.,
\beq
\label{bkt_action}
\begin{aligned}
S_{\rm defect}\rightarrow S_{\rm BKT}&=\frac{2\p^2 J  S^2}{ a^2 \hbar}  \sum_{\W_m,\bq}
\frac{  |\rho_{\bq}(\W_m)|^2 } {  |\bh_{\bq}|^2}\,.
\end{aligned}
\eeq
In this limit, the action cost of the phase slips vanishes, allowing the phase-slip numbers \(\sigma_{\br}(\tau)\) to become arbitrarily large. We make the connection between the emergence of the BKT description for instant vortices and the proliferation of phase slips more explicit by calculating the spin correlation functions in Sec.~\ref{sec:correlation_functions}.

At \(T=0\), the singular part of the phase slips' interaction is logarithmic in imaginary time but local in space. In Refs.~\onlinecite{ajiPRL07,ajiPRB09,ajiPRB10}, a similar singular behavior of the warps was identified to drive a quantum phase transition.  By analogy, we expect a similar phase diagram in our system, where the proliferation of phase slips may drive a quantum phase transition at \(T=0\) while the standard BKT phase transition is suppressed.

There is, however, an important difference from Refs.~\onlinecite{ajiPRL07,ajiPRB09,ajiPRB10}, where the coupling between the two defects is absent and the two defect sectors may be treated as independent variables. The diagonal modes of the Fourier-space action in Eq.~\eqref{gauge_fixed_effective_action} are the longitudinal and transverse components of \(\bm_{\br}(\tau)\), suggesting that a Helmholtz decomposition might achieve this separation (see Appendix~\ref{sec:defect_coupling}). However, these modes do not preserve the integer-valued structure of the Villain fields and therefore cannot be identified as individual defects. We chose an integer analogue of this decomposition that consists of a purely longitudinal phase-slip configuration and an instant-vortex configuration that contains both longitudinal and transverse components. The longitudinal component of the instant-vortex Villain field in Eq.~\eqref{villain_rep_vortex} couples to the phase-slip sector, producing the mixed terms in Eq.~\eqref{defect_action}. Moreover, for the \(z=2\) spin-wave scaling given by \(\W_m\sim q^2\), \(\mathcal{M}_{\rho\rho}\), \(\mathcal{M}_{\rho\sigma}\), and \(\mathcal{M}_{\sigma\sigma}\) all scale as \(1/q^2\) at long wavelengths, so the mixed term cannot be dropped by power counting. The defect variables therefore remain coupled in the dissipative XY model considered here.

\subsection{Correlation functions}
\label{sec:correlation_functions}

\begin{figure}[t]
    \centering
    \begin{tabular}[b]{@{}c@{}}
        \includegraphics[width=0.47\textwidth]{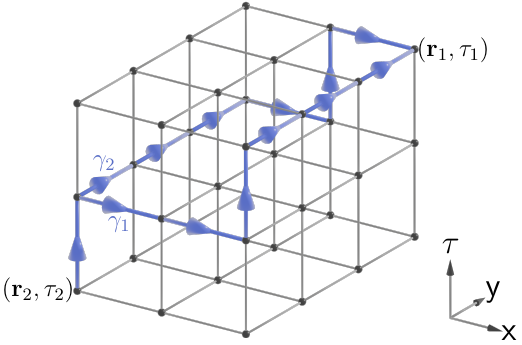}\\
        (a) Alternative paths \(\gamma_1\) and \(\gamma_2\) \\[1ex]
        \includegraphics[width=0.47\textwidth]{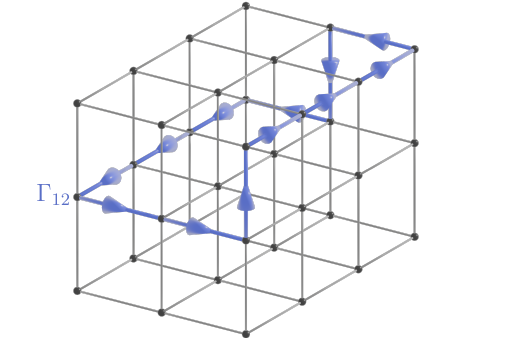}\\
        (b) Loop connecting the alternative paths \(\Gamma_{12}\)
    \end{tabular}
    \caption{Space-time paths (blue) used to construct a manifestly gauge-invariant two-spin operator. (a) Two alternative paths, \(\gamma_1\) and \(\gamma_2\), connecting the space-time points \((\br_1,\tau_1)\) and \((\br_2,\tau_2)\). (b) The two paths differ by a closed loop \(\Gamma_{12}=\gamma_1-\gamma_2\). Since \(\exp(iw_{\Gamma_{12}})=1\), either path gives the same two-spin operator in Eq.~\eqref{winding_open_path_replacement}.}
    \label{fig:correlation_function}
\end{figure}

We now turn to the spin correlation functions and examine how they are modified in the presence of defects. Consider the spin-spin correlation function,
\beq
\label{two_point_spin_correlation}
	\begin{multlined}
   \braket{e^{\io \f_{\br_1}(\tau_1)}e^{-\io \f_{\br_2}(\tau_2)}}=\frac{1}{Z_{\rm Villain}} \sum_{\{ c_{\br}(\tau) , \bm_{\br}(\tau) \}}\\
   \times \int\curly{d\f_\br(\tau)}e^{\io \f_{\br_1}(\tau_1)}e^{-\io \f_{\br_2}(\tau_2)}e^{-S_{\rm Villain}}\,.
   \end{multlined}
\eeq
Note that although a gauge transformation changes the phase difference \(\f_{\br_1}(\tau_1)-\f_{\br_2}(\tau_2)\) by integer multiples of \(2\p\), the operator \(\exp\left(\io \f_{\br_1}(\tau_1)-\io \f_{\br_2}(\tau_2)\right)\) remains gauge-invariant due to the periodicity of the complex exponential. To express the correlation functions in terms of gauge-invariant defects, we replace the phase difference \(\f_{\br_1}(\tau_1)-\f_{\br_2}(\tau_2)\) with the sum of physical phase differences along the links of a space-time path \(\gamma\) from \((\br_2,\tau_2)\) to \((\br_1,\tau_1)\),
\beq
\label{winding_open_path_replacement}
\braket{e^{\io \f_{\br_1}(\tau_1)}e^{-\io \f_{\br_2}(\tau_2)}}\rightarrow\braket{e^{\io w_{\gamma}}}\,,
\eeq
where \(w_\gamma\) is obtained by extending Eq.~\eqref{winding_formula} to the open path \(\gamma\). Two such paths, \(\gamma_1\) and \(\gamma_2\), are shown in Fig.~\ref{fig:correlation_function}(a). This replacement leaves the expectation value unchanged owing to the integer-valued nature of the Villain fields. Furthermore, the apparent path dependence of this replacement is merely an artifact, since the sums along two different paths differ by the winding number of a closed loop [see Fig.~\ref{fig:correlation_function}(b)], which is always an integer multiple of \(2\p\). Integrating out the periodic part of the phase field \(\f^{(p)}_{\br}(\tau)\), we obtain (see Appendix~\ref{sec:spin_correlation_functions})

\beq
\label{two_point_defect_correlation}
\begin{aligned}
    &\braket{e^{\io \f_{\br_1}(\tau_1)}e^{-\io \f_{\br_2}(\tau_2)}}=\braket{e^{\io \f_{\br_1}(\tau_1)}e^{-\io \f_{\br_2}(\tau_2)}}_{\rm SW}\times\\
    & \biggl\langle\exp\biggl\{-\frac{2 \io \p }{\sqrt{\be \hbar N}}\sum_{\W_m,\bq} \frac{e^{\io \bq\cdot \br_1 -\io \W_m \tau_1 }-e^{\io \bq\cdot \br_2 -\io \W_m \tau_2}}{K(\W_m) +D |\bh_{\bq}|^2}\\
    &\qquad \times \biggl[ \frac{ K(\W_m)(1-\de_{\W_m 0}) e^{-\io a \bq\cdot \left( \hat{x}+\hat{y}\right)}\sigma_{\bq}(\W_m) }{\de_\tau g(\W_m) } \\
    &\qquad \qquad +\frac{D h^{y}_{-\bq} e^{\io \W_m \de_\tau}\rho_{\bq}(\W_m) }{ a^2 h^{x}_{\bq} }\biggr]\biggr\}\biggr \rangle_{\rm defect}\,,
\end{aligned}
\eeq
where the spin-wave contribution is given by
\beq
\begin{aligned}
&\braket{e^{\io \f_{\br_1}(\tau_1)}e^{-\io \f_{\br_2}(\tau_2)}}_{\rm SW}=\exp\biggl\{-\frac{D }{ \be N J S^2 a^2 }  \\
&\times  \sum_{\W_m,\bq}\frac{1- \cos  \square{\bq\cdot \left(\br_1-\br_2\right)- \W_m \left(\tau_1-\tau_2\right)}}{  K(\W_m) +D|\bh_{\bq}|^2  }\biggr\}\,,
\end{aligned}
\eeq
and \(\braket{\cdots}_{\rm defect}\) denotes an expectation value evaluated using the defect action.

In Sec.~\ref{sec:defect_action}, we showed that the defect action reduces to the BKT action for instant vortices in the large-\(D\) limit. To obtain the correlations in this limit, we apply the Poisson summation formula to the phase-slip numbers \(\sigma_{\br}(\tau)\). For an arbitrary function \(f[\sigma_{\br}(\tau)]\), the formula reads
\beq
\begin{multlined}
\label{poisson_sum}
\sum_{\sigma_{\br}(\tau)}f[\sigma_{\br}(\tau)]\\
=\int d\sigma^{(c)}_{\br}(\tau)\sum_{\varsigma_{\br}(\tau)}f[\sigma^{(c)}_{\br}(\tau)]e^{2 \io \p \sigma^{(c)}_{\br}(\tau)\varsigma_{\br}(\tau)}\,,
\end{multlined}
\eeq
where \(\sigma^{(c)}_{\br}(\tau)\) is a continuous field and \(\varsigma_{\br}(\tau)\in\mathbb Z\) is its Poisson dual. Applying this transformation to the correlation function in Eq.~\eqref{two_point_defect_correlation} and the partition sum in Eq.~\eqref{defect_partition_sum}, we find that the contributions from nonzero \(\varsigma_{\br}(\tau)\) are exponentially suppressed as \(D\to \infty\). Therefore, retaining only the \(\varsigma_{\br}(\tau)=0\) sector, the spin correlation function at finite temperature reduces, in the thermodynamic limit, to
\beq
\label{bkt_correlation_function}
\begin{multlined}
    \braket{e^{\io \f_{\br_1}(\tau_1)}e^{-\io \f_{\br_2}(\tau_2)}}=\de_{\tau_1\tau_2}\times
    \exp\biggl\{-\frac{ \hbar}{  N J S^2 a^2 \de_\tau }\\
    \times \sum_{\bq}\frac{1-\cos \square { \bq\cdot \left(\br_1-\br_2\right)}}{|\bh_{\bq}|^2}\biggr\} \Biggl\langle\exp\biggl\{-\frac{2\io \p }{\sqrt{ N}a^2}\\
    \times \sum_{\bq} \frac {   h_{-\bq}^{y}  \rho_{\bq}(\tau_1-\de_\tau)\left(e^{\io \bq\cdot \br_1 }-e^{\io \bq\cdot \br_2}\right)}{  h^{x}_{\bq} |\bh_{\bq}|^2  }  \biggr\} \Biggr\rangle_{\rm BKT}\,,
    \end{multlined}
\eeq
where \(S_{\rm BKT}\) is the BKT action defined in Eq.~\eqref{bkt_action}, and the instant vortex field \(\rho_{\bq}(\tau)\) is expressed in mixed momentum–imaginary-time space. In Sec.~\ref{sec:the_xy_limit}, we showed that the \(\al\to 0\) (or \(D\to \infty\)) limit leads to independent classical XY models on each time slice. Equation~\eqref{bkt_correlation_function} demonstrates this correspondence at the level of spin correlation functions: unequal-time correlations vanish, while the equal-time correlations reduce to the standard BKT form~\cite{josePRB77}. Truncating the sum to \(\varsigma_{\br}(\tau)=0\) effectively removes the integer constraint on the phase-slip numbers, replacing the sum over \(\sigma_{\br}(\tau)\) by an integral over the continuous field \(\sigma^{(c)}_{\br}(\tau)\). Physically, the proliferation of phase slips destroys the memory effects induced by the bath and leaves a Coulomb gas of instant vortices on each time slice.

\section{Discussion}
\label{sec:discussion}
The central result of this work is that the defects in the dissipative \((2+1)\)-dimensional XY model may be seen as the gauge invariants of the underlying Villain theory. These defects are vortex loops, which may be non-redundantly captured by instant vortices and phase slips. In previous dissipative Villain formulations, the integer field \(c_{\br}(\tau)\) was not introduced, and we eventually make the same gauge-fixing choice \(c_{\br}(\tau)=0\) in Sec.~\ref{sec:instant_vortices_and_phase_slips}. The field was retained initially because the gauge-theoretic formulation provides a transparent lattice-level identification of defects as winding sectors. This formulation also makes it clear that imposing periodic boundary conditions on the Villain fields is not necessary and would, in fact, exclude physical configurations in the Villain approximation. This is an important consideration for finite temperature but is not expected to cause differences at zero temperature when the time dimension becomes non-compact. For the same reason, we did not pay similar attention to the spatial boundary conditions and worked in the limit of large system size, as is standard in the two-dimensional XY literature.

The defect dynamics are captured by the action in Eq.~\eqref{defect_action}. This action exhibits two notable features: first, the defects are coupled and cannot be treated independently; second, the action appears highly anisotropic and singular at \(q^{x}=0\). Both features may be viewed as stemming from the vortex line that an instant vortex must carry to the spatial boundary, which we chose to orient along \(\hat{x}\) in Fig.~\ref{fig:basis_vortex_loops}(d).

The coupling of the defects is expected from symmetry arguments. The choice of \(\hat{x}\)-direction when defining the instant vortex is arbitrary, and an equivalent definition could be made using the \(\hat{y}\)-direction. As shown in Fig.~\ref{fig:superposition_of_vortex_loops}(d), the latter can be constructed from the former by composing it with phase-slip configurations. If the instant-vortex and phase-slip sectors were independent, the action of the resulting configuration would be the sum of the instant-vortex action and a positive phase-slip contribution. This is incompatible with spatial symmetry, which requires the two orientations to have the same bulk action. Therefore, a mixed coupling between instant vortices and phase slips is necessary.

The anisotropy of the action is likewise a consequence of choosing the branch-cut path to spatial infinity for the instant vortex. When \(c_{\br}(\tau)=0\), the instant vortex contains both a longitudinal and a transverse component. The transverse part is independent of the branch-cut path and yields the Coulomb interaction, whereas the longitudinal part renders the action path-dependent; specifically, the path to infinity in the \(\hat{x}\)-direction produces the \(q^{x}\) pole. Since physical observables must remain rotation-invariant, this pole and the accompanying anisotropy are merely artifacts of our anisotropic choice. Rotational symmetry is manifest when the defect action is written in terms of the vortex density and current [see Eq.~\eqref{vortex_action} in Appendix~\ref{sec:derivation_of_the_defect_action}], although this basis is redundant. One regime where the rotation symmetry may be readily recovered in the basis of instant vortices and phase slips is the large-\(D\) limit discussed in Sec.~\ref{sec:correlation_functions}. When the phase slips proliferate, the spatial path to infinity can be arbitrarily deformed by composing the instant vortex with phase slips. In this limit, the integer constraint on the phase-slip numbers can be relaxed, and consequently, integrating over \(\sigma_{\br}(\tau)\) projects out the longitudinal fluctuations, isolating the transverse part of the action and recovering rotational invariance.

\section{Conclusion}
\label{sec:conclusion}
The defect formulation developed in this work provides a framework for understanding the signatures of the BKT transition in physical magnets using spintronic measurements. We established a direct connection between physical observables and the defect ensemble by relating the spin correlation functions to the statistics of instant vortices and phase slips in Eq.~\eqref{two_point_defect_correlation}. Together, these defects characterize the vortex loops that describe the space-time trajectories of vortices (Fig.~\ref{fig:vortex_worldlines}). Understanding their statistics is therefore expected to provide microscopic insight into vortex dynamics across different phases, which is typically described phenomenologically using a Langevin equation~\cite{ambegaokarPRL78,ambegaokarPRB80,minnhagenRMP87}.

An important next step is to determine the phase diagram through an RG analysis of the defect action. The zero-temperature phase transitions of XY models with on-site dissipation show novel critical behavior.~\cite{wagenblastPRL97,tewariEPL06} Reference~\onlinecite{wagenblastPRL97} predicted a line of fixed points, but its Ginzburg-Landau analysis breaks down for strong \(\al\)~\cite{vishwanathPRB04}. For weak Josephson coupling, Ref.~\onlinecite{tewariEPL06} found a transition from a decoupled floating phase to a globally coupled phase at a critical dissipation strength. Our approach offers a route to understand the role of defects in driving quantum phase transitions and to extend these zero-temperature studies to finite temperatures. Previous defect-based RG analyses treated the defects independently.~\cite{ajiPRL07,ajiPRB09,ajiPRB10,houPRB16} However, our formulation reveals a coupling between instant vortices and phase slips that cannot be neglected on the basis of Gaussian scaling analysis alone. Consequently, the instant-vortex fugacity, the phase-slip fugacity, and the mixed kernel must be renormalized together, rather than relying on separate RG treatments of the vortex and phase-slip sectors. This coupled RG analysis would establish when instant vortices and phase slips proliferate or bind, ultimately organizing the fixed-point structure of the theory. The closed-system limit discussed in Sec.~\ref{sec:correlation_functions} provides a partial answer: phase slips proliferate, while the instant vortices are described by the BKT ensemble.

An alternative approach to investigate these questions is through direct experiments or Monte Carlo simulations. The correlation functions could then provide insight into the defect statistics by inverting Eq.~\eqref{two_point_defect_correlation}. However, since \(\f_{\br}(\tau)\) need not be periodic in imaginary time (see Sec.~\ref{sec:imaginary_time_circle_winding}), Monte Carlo methods require special care at finite temperatures when the dissipative term is treated in its non-compact quadratic form, for example,
\beq
\label{non_compact_dissipation}
S_{\rm diss}=\frac{ \p \al S^2}{2(\beta\hbar)^2}\int_0^{\be \hbar} d\tau\,d\tau'\sum_{\br} \frac{\round{\f_{\br}(\tau)-\f_{\br}(\tau')}^2}{\sin^2 \square{\frac{ \pi}{\beta \hbar}(\tau-\tau')}}\,.
\eeq
Once non-periodic boundary conditions are imposed, the time integration intervals (summation intervals in discrete time) must also be chosen carefully to preserve time-translation invariance (see Sec.~\ref{sec:time_translation_invariance}).

Finally, the framework developed here applies beyond dissipative magnets. The compact Kardar-Parisi-Zhang (KPZ) equation describing exciton-polariton condensates can be interpreted in terms of a dual electrodynamics, with the vortex number and currents acting as source terms.~\cite{siebererPRB16} In the absence of the KPZ nonlinearity, this theory reduces, at high temperatures, to a diffusive one with the same starting action as ours. While Ref.~\onlinecite{wachtelPRB16} investigated vortex screening caused by the KPZ nonlinearity within a semiclassical framework, its influence on phase slips remains to be explored.

\section*{Acknowledgments}
The authors thank Sriram Ganeshan for valuable discussions and acknowledge support by NSF CAREER Award No. DMR-2238135. S.K. acknowledges the use of ChatGPT (GPT-6) and Claude Opus 5.5 to explore potential mechanisms for on-site dissipation.

\makeatletter
\global\let\auto@bib\@empty
\makeatother
\makeatletter
\global\bibstartnumber=0
\makeatother
\end{bibunit}

\begin{bibunit}
\def\biblastlabel{LastAppendixBibItem}

\clearpage
\appendix
\onecolumngrid

\section{Integrating out the electron bath}
\label{sec:integrating_out_the_electron_bath}
The Matsubara formalism describes the equilibrium partition function as an imaginary-time functional integral on a periodic time contour that runs from \(\tau=0\) to \(\be \hbar\), where \(\be=1/k_B T\) is the inverse temperature. Within this formalism, the path integral in Eq.~\eqref{microscopic_path_integral} may be obtained from Eq.~\eqref{hamiltonian} by expressing the thermal density operator \(e^{-\be \hat{H}_{\rm total}}\) as a Trotter product and inserting overcomplete sets of coherent states~\cite{klauderPRD79,auerbachBOOK94} between each pair of consecutive imaginary-time slices. The spin field \(\bS_\br(\tau)\) obeys periodic boundary conditions in imaginary time, while the fermion fields \(\Psi(\bx,\tau)\) and \( \bar\Psi(\bx,\tau)\) are anti-periodic, leading to the following frequency Fourier transforms:
\beq
\label{periodic_fourier_basis}
\begin{aligned}
\bS_\br(\tau+\be \hbar)=\bS_\br(\tau)\,&\implies\,\bS_\br(\tau)=\frac{1}{ \sqrt{\be \hbar }}\sum_{\W_m}\bS_\br(\W_m)e^{-\io \W_m \tau}\,,\\
  \Psi(\bx,\tau+\be \hbar)=-\Psi(\bx,\tau)\, &\implies \,\Psi(\bx,\tau)=\frac{1}{ \sqrt{\be \hbar }}\sum_{\w_m}\Psi(\bx,\w_m)e^{-\io \w_m \tau}\,,\\
\bar{\Psi}(\bx,\tau+\be \hbar)=-\bar{\Psi}(\bx,\tau)\,&\implies \,\bar{\Psi}(\bx,\tau)=\frac{1}{ \sqrt{\be \hbar }}\sum_{\w_m}\bar{\Psi}(\bx,\w_m)e^{\io \w_m \tau}\,,
\end{aligned}
\eeq
where $\w_m=(2 m+1)\p/(\be \hbar) $ are the odd Matsubara frequencies and $\W_m=2 m\p /(\be \hbar) $ are the even Matsubara frequencies.

We model the metal as a non-interacting electron gas in the region \(z<0\) with a large potential \(V_0\) in \(z>0\), so that the metal action is given by
\beq
\label{smetal_appendix}
S_{\rm metal}
=\frac{1}{\hbar}\int_{0}^{\be\hbar}d\tau
\int d^3\bx\,\bar\Psi(\bx,\tau)
\left(\hbar\partial_\tau
+\hat{\mathcal{H}}-\mu\right)\Psi(\bx,\tau)\,,
\eeq
where \(\mu\) is the chemical potential of the electrons and
\beq
\label{hamiltonian_appendix}
\hat{\mathcal{H}}
=
-\frac{\hbar^2}{2m_e}\boldsymbol{\nabla}^2
+V_0\Theta(z)\,,
\eeq
is the single-particle Hamiltonian. Here \(m_e\) is the electron mass, \(\Theta(z)\) is the Heaviside step function, and the hat indicates that \(\hat{\mathcal{H}}\) is a \(2\times 2\) matrix in electron spin space, proportional to the identity. We take \(V_0>\mu\) so that the occupied electron states are evanescent outside the metal.

The fermionic fields may be expressed as linear combinations of the spatial eigenfunctions of the single-particle Hamiltonian, 
\beq
\Psi(\bx,\tau)
=\int \frac{d^3\bk}{(2\p)^3}u_{\bk}(\bx)\Psi_{\bk}(\tau)\,,\,\bar\Psi(\bx,\tau)
=\int \frac{d^3\bk}{(2\p)^3}u_{\bk}^{*}(\bx)\bar{\Psi}_{\bk}(\tau)\,,
\eeq
where the eigenfunctions \(u_{\bk}(\bx)\) and their corresponding energies \(\epsilon_{\bk}\) are given by
\beq
\begin{aligned}
k^z>0\,:\,u_{\bk}(\bx)&=e^{\io\bk^\parallel\cdot\bx}\times
\begin{cases}
\displaystyle
e^{\io k^zz}
+\frac{k^z-\sqrt{(k^z)^2-2m_eV_0/\hbar^2+\io0^+}}
{k^z+\sqrt{(k^z)^2-2m_eV_0/\hbar^2+\io0^+}}
e^{-\io k^zz},
&z<0,\\
\displaystyle
\frac{2k^z}
{k^z+\sqrt{(k^z)^2-2m_eV_0/\hbar^2+\io0^+}}
e^{\io z\sqrt{(k^z)^2-2m_eV_0/\hbar^2+\io0^+}},
&z\geq0,
\end{cases}\\
\epsilon_{\bk}&=\frac{\hbar^2\bk^2}{2m_e}\,,\\
k^z<0\,:\,u_{\bk}(\bx)&=e^{\io\bk^\parallel\cdot\bx}\times
\begin{cases}
\displaystyle
\frac{2k^z}
{k^z-\sqrt{(k^z)^2+2m_eV_0/\hbar^2}}
e^{-\io z\sqrt{(k^z)^2+2m_eV_0/\hbar^2}},
&z<0,\\
\displaystyle
e^{\io k^z z}
+\frac{k^z+\sqrt{(k^z)^2+2m_eV_0/\hbar^2}}
{k^z-\sqrt{(k^z)^2+2m_eV_0/\hbar^2}}
e^{-\io k^z z},
&z\geq0,
\end{cases}\\
\epsilon_{\bk}&=\frac{\hbar^2\bk^2}{2m_e}+V_0\,,
\end{aligned}
\eeq
with the square roots evaluated on their principal branches. For a fixed in-plane momentum $\bk^\parallel$, with ``in-plane energy'' \(E_{\bk^{\parallel}}=\hbar^2(\bk^\parallel)^2/2m_e\), there are two
degenerate modes for energies \(\epsilon_{\bk}>V_0+E_{\bk^{\parallel}}\), corresponding to waves incident from either side of the interface. For \(\epsilon_{\bk}<V_0+E_{\bk^{\parallel}}\), there is only one mode per energy, which is evanescent in the $z>0$ region. These modes are orthogonal and normalized such that \(\int d^3\bx\,u^*_{\bk}(\bx)u_{\bk'}(\bx)=(2\pi)^3\de(\bk-\bk')\).

\begin{figure}[htbp]
\centering
\includegraphics{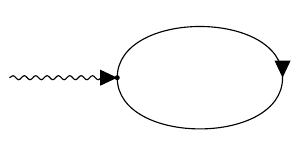}%
\hspace{1.5em}%
\includegraphics{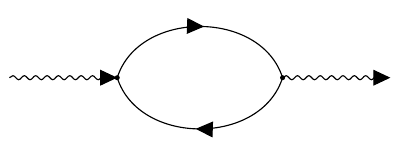}
\caption{First-order (left) and second-order (right) one-loop contributions to the effective spin action from integrating out the electron bath. Solid lines denote electron propagators, and wavy lines denote magnetic spin fields.}
\label{fig:effective_action_orders}
\end{figure}

The Green's function of $S_{\rm metal}$ is proportional to the identity in electron spin space and given by
\beq
\label{greens_function_def}
\hG(\bx,\bx';\w_m)
=\int\frac{d^3\bk}{(2\pi)^3}
\frac{u_{\bk}(\bx)u_{\bk}^{*}(\bx')}
{-\io\w_m+(\epsilon_{\bk}-\mu)/\hbar}\,.
\eeq
Integrating out the fermions,
\beq
\label{integrate_out_fermions}
\begin{multlined}
\int\{d\psi_\s(\bx,\tau)\}\int\{d\bar\psi_\s(\bx,\tau)\}e^{-S_{\rm metal}-S_{\rm c}}=Z_{\rm metal}e^{-S_{\rm bath}}\,,
\end{multlined}
\eeq
leads to an effective action \(S_{\rm bath}\) containing all the one-loop diagrams (see Fig.~\ref{fig:effective_action_orders}).

Under the assumption of local magnet-metal exchange coupling, $J_{\rm c}(\br-\bx)=J_{\rm c}a^3\de(\br-\bx)$, the effective action up to second order in \(J_{\rm c}\) is given by 
\beq
\begin{aligned}
\label{full_bath_action}
S_{\rm bath}
&=\frac{J_{\rm c}a^3}{2\hbar\sqrt{\be\hbar}}
\sum_{\br}\sum_{\w_m}\sum_{\nu}
S^\nu_{\br}(\W_m=0)
\tr\square{\hta^\nu\hG(\br,\br;\w_m)}\\
&\quad+\frac{J_{\rm c}^2a^6}{8\be\hbar^3}
\sum_{\br \br'}\sum_{\W_m \w_m}\sum_{\nu \nu'}
S^\nu_{\br}(-\W_m)S^{\nu'}_{\br'}(\W_m)\tr\square{
\hta^\nu\hG(\br,\br';\w_m+\W_m)
\hta^{\nu'}\hG(\br',\br;\w_m)
}\,,
\end{aligned}
\eeq
where \(\nu,\nu'\in \{x,y,z\}\)  label the spin components. Because of translation invariance in the \(z=0\) plane, the second-order term may be expressed as
\beq
S^{(2)}_{\rm bath}=\sum_{\br\br'}\sum_{\W_m}\sum_{\nu \nu'}S^{\nu}_{\br}(-\W_m)\chi_{\nu \nu'}(\br-\br',\W_m)S^{\nu'}_{\br'}(\W_m)\,,
\eeq 
where \(\chi_{\nu \nu'}(\br-\br',\W_m)\) is the spin-spin susceptibility and may be expressed as a Fourier integral,
\beq
    \chi_{\nu \nu'}(\br-\br',\W_m)=\int\frac{d^2\bq}{(2\pi)^2}\chi_{\nu \nu'}(\bq,\W_m)e^{\io\bq\cdot\br}e^{-\io\bq\cdot\br'}\,.
\eeq
Since the electron Hamiltonian is spin independent, the first-order term vanishes under the trace in Eq.~\eqref{full_bath_action} while \(\chi_{\nu \nu'}\) becomes diagonal,
\begin{align}
\label{chir}
\chi_{\nu \nu'}(\bq,\W_m)&=\frac{J^2_{\rm c}a^6 \de_{\nu \nu'}}{4\be\hbar^3 }\sum_{\w_m}\int\frac{d^2\bk^{\parallel}}{(2\pi)^2}\,g_{\bk^\parallel+\bq}(\w_m+\W_m)g_{\bk^\parallel}(\w_m)\,,
\end{align}
where \(g_{\bk^\parallel}(\w_m)\) is the momentum-space electron Green's function obtained by setting \(z\) and \(z'\) to zero in Eq.~\eqref{greens_function_def},
\beq
\label{sgf}
g_{\bk^\parallel}(\w_m)=\frac{\sqrt{2m_e}}{V_0}\square{
\sqrt{E_{\bk^{\parallel}}-\mu-\io\hbar\w_m+V_0}
-\sqrt{E_{\bk^{\parallel}}-\mu-\io\hbar\w_m}
}\,.
\eeq
We analyze Eq.~\eqref{chir} in its spectral representation, in which the Matsubara sum is replaced by a real-frequency integral,
\beq
\label{chir_analytic_cont}
\begin{aligned}
\chi^{R/A}_{\nu \nu'}(\bq,\W)
&=\left.\chi_{\nu \nu'}(\bq,\W_m)
\right|_{\io \W_m\to\W\pm \io 0^+}\,,\\
&=\frac{J_{\rm c}^2a^6\delta_{\nu \nu'}}{8\hbar^2 }
\int\frac{d^2\bk^\parallel}{(2\pi)^2}\int_{-\infty}^{\infty}
\frac{d\omega}{2\pi \io}
\square{\tanh\round{\frac{\be \hbar \w }{2}}-1}\\
&\quad\times\Big[
g^{R/A}_{\bk^\parallel+\bq}(\omega+\Omega)
\left(g^R_{\bk^\parallel}(\omega)
-g^A_{\bk^\parallel}(\omega)\right)+
g^{A/R}_{\bk^\parallel}(\omega-\Omega)
\left(g^R_{\bk^\parallel+\bq}(\omega)
-g^A_{\bk^\parallel+\bq}(\omega)\right)
\Big]\,,
\end{aligned}
\eeq
where the retarded/advanced surface Green's functions may be obtained by analytically continuing Eq.~\eqref{sgf} to the upper/lower half plane,
\beq
\begin{aligned}
&g^{R/A}_{\bk^\parallel}(\w)
=\frac{\sqrt{2m_e}}{V_0}\square{
\sqrt{E_{\bk^\parallel}-\mu-
\hbar (\w\pm \io 0 ^{+})+V_0 }
-\sqrt{E_{\bk^\parallel}-\mu-
\hbar (\w\pm \io 0 ^{+})}
}\,.
\end{aligned}
\eeq
Assuming that the relevant magnetic fluctuations occur on length and time scales much longer than those of the electrons, we approximate the susceptibilities by their long-wavelength, low-frequency expansions. The constant term \(\chi^R_{\nu \nu'}(\boldsymbol{0},0)\) does not affect the dynamics under the constraint \(|\bS_{\br}(\tau)|=S\). Since there is no preferred direction, the leading momentum dependence is proportional to \(\bq^2\), and this term merely renormalizes the exchange interaction already present in the action. With both terms dropped, Eq.~\eqref{chir_analytic_cont} reduces to
\beq
\begin{aligned}
\chi^R_{\nu \nu'}(\bq,\W)
&\approx -\io \al a^2 \W \de_{\nu \nu'} \implies \chi_{\nu \nu'}\left(\mathbf{q},\W_m\right) \approx   \alpha a^2 |\W_m| \de_{\nu \nu'} \,,
\end{aligned}
\eeq
where
\beq
\label{alpha_microscopic}
\begin{aligned}
\al&=\frac{J_{\rm c}^2a^4}{8\hbar^2 }
\int\frac{d^2\bk^\parallel}{(2\pi)^2}
\int_{-\infty}^{\infty}\frac{d\w}{2\pi}
\square{\tanh\round{\frac{\be\hbar\w}{2}}-1}
\square{g^R_{\bk^\parallel}(\w)-g^A_{\bk^\parallel}(\w)}
\square{
\frac{\partial g^R_{\bk^\parallel}(\w)}{\partial\w}
-\frac{\partial g^A_{\bk^\parallel}(\w)}{\partial\w}
}\\
&=-
\frac{\be J_{\rm c}^2a^4}{32\hbar }
\int\frac{d^2\bk^\parallel}{(2\pi)^2}
\int_{-\infty}^{\infty}\frac{d\w}{2\pi}\,
\operatorname{sech}^2\round{\frac{\be\hbar\w}{2}}
\square{g^R_{\bk^\parallel}(\w)-g^A_{\bk^\parallel}(\w)}^2\,,
\end{aligned}
\eeq
represents the (dimensionless) strength of viscous damping induced by the bath. Upon transforming back to imaginary time~\cite{kamenevBOOK11}, the bath action reduces to the on-site dissipation in Eq.~\eqref{magnet_bath_action} of the main text.

We note that Ref.~\onlinecite{vishwanathPRB04} questioned the applicability of on-site dissipation in Josephson junction arrays coupled to a metallic ground plane. In our setting, an analogous issue arises due to spin conservation: if the spin transferred from the magnet to the conduction electrons cannot leave~\cite{tserkovnyakPRB02}, the bath-induced dissipative kernel vanishes at long wavelengths, causing the on-site terms to disappear. However, in realistic heavy-metal layers such as Pt, the spin currents pumped into the metal are not expected to return to the magnet, which the \(d\to\infty\) limit captures. The integral in Eq.~\eqref{alpha_microscopic} is well defined and nonzero; for example, the zero-temperature calculation gives
\beq
\begin{aligned}
\al
&\approx -\frac{J_{\rm c}^2 a^4}{16\p \hbar^2}
\int\frac{d^2\bk^\parallel}{(2\pi)^2}
\square{g^R_{\bk^\parallel}\round{0}-g^A_{\bk^\parallel}\round{0}}^2
\,,\\
&= \frac{J^2_{\rm c}a^4 m_e^2}{4\p^2 \hbar^4 V_0^2}
\int_{0}^{\infty} dE_{\bk^\parallel}
\Bigg[
\sqrt{\mu-E_{\bk^{\parallel}}}\,
\Theta\round{\mu-E_{\bk^{\parallel}}}-
\sqrt{\mu-V_0-E_{\bk^{\parallel}}}\,
\Theta\round{\mu-V_0-E_{\bk^{\parallel}}}
\Bigg]^2=\frac{J_{\rm c}^2a^4 k_F^4}{32\p^2  V_0^2}\,,
\end{aligned}
\eeq
where \(k_F=\sqrt{2m_e\mu}/\hbar\) is the Fermi wave vector. This calculation of the on-site dissipation strength provides a microscopic justification for our model.

\section{Boundary conditions in imaginary time}
\label{sec:boundary_conditions_in_imaginary_time_appendix}
The physical configuration is periodic in imaginary time with period \(\be \hbar\). Since \(\bS_{\br}(\tau)\) is gauge-invariant and therefore physical, it must satisfy this periodicity. However, this does not require the phases \(\f_{\br}(\tau)\) to be periodic since they may change by integer multiples of \(2\p\),
\beq
\label{phiboundarycondition}
    \f_{\br}(\tau+\be \hbar)=\f_{\br}(\tau)+2\p \kappa_{\br}(\tau)\,,
\eeq
where \(\kappa_{\br}(\tau)\) is an integer. The Villain fields \(c_{\br}(\tau)\) and \(\bm_{\br}(\tau)\) are similarly gauge-dependent and need not be strictly periodic. Instead, the physical phase differences in Eq.~\eqref{covariant_derivatives} are required to be periodic. For \(\bDe\f_{\br}(\tau)-2\p\bm_{\br}(\tau)\), this gives
\beq
\label{mboundarycondition}
    \bm_{\br}(\tau+\be \hbar)=\bm_{\br}(\tau)+\bDe \kappa_{\br}(\tau)\,.
\eeq
The field \(c_{\br}(\tau)\) may likewise acquire an integer shift \(\zeta_{\br}(\tau)\),
\beq
\label{cboundarycondition}
    c_{\br}(\tau+\be \hbar)=c_{\br}(\tau)+\zeta_{\br}(\tau)\,.
\eeq
The periodicity of \(\De_\tau \f_{\br}(\tau)-2\p \De_\tau c_{\br}(\tau)\) then requires
\beq
    \De_\tau\left(\kappa_{\br}(\tau)-\zeta_{\br}(\tau)\right)=0 \implies \kappa_{\br}(\tau)-\zeta_{\br}(\tau)=\bar{\kappa}_{\br}\,,
\eeq
where \(\bar{\kappa}_{\br}\in \mathbb{Z}\) is independent of imaginary time. Therefore, the full set of boundary conditions is
\beq
\label{twisted_boundary_conditions_appendix}
\begin{aligned}
    &\f_{\br}(\tau+\be \hbar)=\f_{\br}(\tau)+2\p \zeta_{\br}(\tau)+2\p \bar{\kappa}_{\br}\,,\\
    &\bm_{\br}(\tau+\be \hbar)=\bm_{\br}(\tau)+\bDe \zeta_{\br}(\tau)+\bDe\bar{\kappa}_{\br}\, ,\\
    &c_{\br}(\tau+\be \hbar)=c_{\br}(\tau)+\zeta_{\br}(\tau)\,.
\end{aligned}
\eeq
In Eq.~\eqref{twisted_boundary_conditions}, we omit \(\zeta_{\br}(\tau)\), since it is an auxiliary variable that does not contribute to the Villain action.

\section{Time-translation invariance}
\label{sec:time_translation_invariance_appendix}
Before constructing the discrete Villain action, we first define the discrete form of the dissipative action in Eq.~\eqref{dissipative_xy_action}. Let \(\tau\) and \(\tau'\) be summed over the intervals \(\mathcal I= \{\tau_\ast,\tau_\ast+\delta_\tau,\ldots, \tau_\ast+\beta\hbar-\delta_\tau\}\) and \(\mathcal J= \{s(\tau),s(\tau)+\delta_\tau,\ldots, s(\tau)+\beta\hbar-\delta_\tau\}\), where the starting point of \(\mathcal J\), denoted by \(s(\tau)\), may depend on \(\tau\). The action then reads
\beq
\label{dissipative_xy_regulated}
\begin{multlined}
S_{\rm eff}=-\frac{JS^2\de_\tau}{\hbar}\sum_{\tau \in \mathcal{I}}\sum_{\sang{\br\br'}}\cos(\f_\br(\tau)-\f_{\br'}(\tau))+\frac{ \p \al S^2 \de_\tau^2}{(\beta\hbar)^2} \sum_{\tau \in \mathcal{I}}\sum_{\tau' \in \mathcal{J}} \sum_{\br}\frac{1-\cos(\f_\br(\tau)-\f_\br(\tau'))}{\sin^2 \square{\frac{ \pi}{\beta \hbar}(\tau-\tau')}+0^{+}}\,.
\end{multlined}
\eeq
We introduced the regulator to properly define the discrete action when \(\tau-\tau'\) is an integer multiple of \(\be\hbar\). In such cases, the numerator \(1-\cos(\f_\br(\tau)-\f_\br(\tau'))\) vanishes due to the boundary conditions specified in Eq.~\eqref{twisted_boundary_conditions}, so the corresponding term does not contribute to the action. The corresponding Villain action is given by
\beq
\label{villain_regulated}
    \begin{multlined}
    S_{\rm Villain}=\frac{J S^2 \delta_\tau}{2 \hbar} \sum_{\tau\in \mathcal{I}}\sum_{\br}|\bDe\f_{\br}(\tau) -2\p \bm_{\br}(\tau) |^2 +\frac{ \p \al S^2\de_\tau^2}{2(\beta\hbar)^2}  \sum_{\tau\in \mathcal{I}}\sum_{\tau'\in \mathcal{J}}\sum_{\br}\frac{(\f_\br(\tau)-2\p c_\br(\tau)-\f_\br(\tau')+2\p c_\br(\tau'))^2}{\sin^2 \square{\frac{ \pi}{\beta \hbar}(\tau-\tau')}+0^{+}}\,.
    \end{multlined}
\eeq

We now show that the naive choice \(s(\tau)=s_\ast\), corresponding to fixed summation intervals for both \(\tau\) and \(\tau'\), does not preserve imaginary-time translation invariance. Under a translation by one time step, the fields transform as \(\mathcal T_{\delta_\tau}\f_{\br}(\tau)= \f_{\br}(\tau+\de_\tau)\), \(\mathcal T_{\delta_\tau}\bm_{\br}(\tau)= \bm_{\br}(\tau+\de_\tau)\) and \(\mathcal T_{\delta_\tau}c_{\br}(\tau)= c_{\br}(\tau+\de_\tau)\). Using the boundary conditions in Eq.~\eqref{twisted_boundary_conditions} of the main text, the difference \(\de S_{\rm Villain}= \mathcal T_{\delta_\tau} S_{\rm Villain}-  S_{\rm Villain}\) simplifies to
\beq
\begin{multlined}
    \de S_{\rm Villain}=\frac{ 2\p^2 \al S^2\de_\tau^2}{(\beta\hbar)^2}\sum_{\br}\sum_{\tau=0}^{\be \hbar-\de_\tau} \bar{\kappa}_{\br}\square{\frac{\f_\br(\tau_\ast)-2\p c_\br(\tau_\ast)-\f_\br(-\tau+s_\ast)+2\p c_\br(-\tau+s_\ast)}{\sin^2 \square{\frac{ \pi}{\beta \hbar}(\tau_\ast+\tau-s_\ast)}+0^{+}}}\\
    -\frac{ 2\p^2 \al S^2\de_\tau^2}{(\beta\hbar)^2} \sum_{\br}\sum_{\tau=0}^{\be \hbar-\de_\tau}\bar{\kappa}_{\br}\square{\frac{\f_\br(\tau+\tau_\ast)-2\p c_\br(\tau+\tau_\ast)-\f_\br(s_\ast)+2\p c_\br(s_\ast)}{\sin^2 \square{\frac{ \pi}{\beta \hbar}(\tau+\tau_\ast-s_\ast)}+0^{+}}}\,,
\end{multlined}
\eeq
which is generically nonzero. As an explicit example, consider the winding configuration \(\f_{\br}(\tau)=(2\p \tau /\be \hbar)\de_{\br \br_0}\) with a periodic \(c_{\br}(\tau)=\de_{\br \br_0}\tilde{\de}_{\tau s_1}=\de_{\br \br_0}\sum_{n\in\mathbb Z}\de_{\tau, s_1-n\be \hbar} \), where we choose a time slice \(s_1\) which is not separated by an integer multiple of \(\be \hbar\) from \(\tau_\ast\) and \(s_\ast\). We find
\beq
\begin{multlined}
    \de S_{\rm Villain}=\frac{ 4\p^3 \al S^2\de_\tau^2}{(\beta\hbar)^2}\square{\frac{1}{\sin^2 \square{\frac{ \pi}{\beta \hbar}(\tau_\ast-s_1)}+0^{+}}+\frac{ 1}{\sin^2 \square{\frac{ \pi}{\beta \hbar}(s_1-s_\ast)}+0^+}}\,,
\end{multlined}
\eeq
which is nonzero.

Rather than determining the full family of translation-invariant interval choices, we now consider a relative-time prescription in which the summation intervals for \(\tau\) and \(u=\tau'-\tau\) are fixed independently. This corresponds to \(s(\tau)-\tau=s_\ast\). Writing the Villain action in terms of \(u\), we obtain
\beq
    \begin{multlined}
    S_{\rm Villain}=\frac{J S^2 \delta_\tau}{2 \hbar} \sum_{\br}\sum_{\tau=\tau_\ast}^{\tau_\ast+\be \hbar-\de_\tau}|\bDe\f_{\br}(\tau) -2\p \bm_{\br}(\tau) |^2 \\
    +\frac{ \p \al S^2\de_\tau^2}{2(\beta\hbar)^2}  \sum_{\br}\sum_{\tau=\tau_\ast}^{\tau_\ast+\be \hbar-\de_\tau}\sum_{u=s_\ast}^{s_\ast+\be \hbar-\de_\tau}\frac{(\f_\br(\tau)-2\p c_\br(\tau)-\f_\br(\tau+u)+2\p c_\br(\tau+u))^2}{\sin^2 \square{\frac{ \pi u}{\beta \hbar}}+0^+}\,.
    \end{multlined}
\eeq
Under translation by one imaginary-time step,
\beq
    \begin{multlined}
    \mathcal T_{\delta_\tau} S_{\rm Villain}=\frac{J S^2 \delta_\tau}{2 \hbar} \sum_{\br}\sum_{\tau=\tau_\ast+\de_\tau}^{\tau_\ast+\be \hbar}|\bDe\f_{\br}(\tau) -2\p \bm_{\br}(\tau) |^2 \\
    +\frac{ \p \al S^2\de_\tau^2}{2(\beta\hbar)^2}  \sum_{\br}\sum_{\tau=\tau_\ast+\de_\tau}^{\tau_\ast+\be \hbar}\sum_{u=s_\ast}^{s_\ast+\be \hbar-\de_\tau}\frac{(\f_\br(\tau)-2\p c_\br(\tau)-\f_\br(\tau+u)+2\p c_\br(\tau+u))^2}{\sin^2 \square{\frac{ \pi u}{\beta \hbar}}+0^{+}}\,.
    \end{multlined}
\eeq
The two expressions differ only in the summation interval for \(\tau\). The summand is periodic in \(\tau\), so shifting the \(\tau\) summation interval by one time step leaves the sum unchanged. Therefore \(\mathcal T_{\delta_\tau}S_{\rm Villain}=S_{\rm Villain}\),
and the relative-time prescription preserves imaginary-time translation invariance.

We now restrict our attention to time-translation invariant prescriptions and derive the corresponding simplified action in Fourier space. The non-periodicity in the boundary conditions in Eq.~\eqref{twisted_boundary_conditions} may be alleviated by expressing each field as the sum of its periodic and non-periodic components,
\beq
\label{periodic_plus_non_periodic}
\begin{multlined}
	\f_{\br}(\tau)=\frac{1}{\sqrt{\be \hbar N}} \sum_{\bq, \W_m}\f^{(p)}_{\bq}(\W_m)e^{\io \bq\cdot \br}e^{-\io \W_m \tau}+\frac{2\p \tau}{\be \hbar \sqrt{N}}\sum_{\bq} \bar{\kappa}_\bq e^{\io \bq\cdot \br}\,,\\
     \bm_{\br}(\tau)=\frac{1}{\sqrt{\be \hbar N}} \sum_{\bq, \W_m}\bm_{\bq}^{(p)}(\W_m)e^{\io \bq\cdot \br}e^{-\io \W_m \tau}+\frac{ a\tau}{\be \hbar \sqrt{N}}\sum_{\bq} \bh_{\bq}\bar{\kappa}_\bq e^{\io \bq\cdot \br}\,,\\
     c_{\br}(\tau)=\frac{1}{\sqrt{\be \hbar N}} \sum_{\bq, \W_m}c^{(p)}_{\bq}(\W_m)e^{\io \bq\cdot \br}e^{-\io \W_m \tau}\,,
\end{multlined}
\eeq
where \(N\) is the number of magnetic sites and \(\bh_{\bq}= (h_{\bq}^{x},h_{\bq}^{y})= \frac{1}{a}(e^{\io a \bq\cdot\hat{x} }-1,  e^{\io a \bq\cdot\hat{y} }-1)\) is the Fourier-space lattice derivative. The symbols \(\f^{(p)}_{\mathbf q}(\Omega_m)\), \(c^{(p)}_{\mathbf q}(\Omega_m)\) and \(\mathbf m^{(p)}_{\mathbf q}(\Omega_m)\) are the Fourier components of the periodic parts of the Villain fields \(\f_{\br}(\tau)\), \(c_{\br}(\tau)\) and \(\bm_{\br}(\tau)\). Because of the time-discretization, the independent frequencies are restricted to an interval of width \(2\p/\de_\tau\). We choose the frequencies \(\W_m=2\p m/(\be\hbar)\) in the range \(\W_m\in [-\p/\de_\tau,\p/\de_\tau)\), corresponding to the cutoff \(\Omega_c=\pi/\delta_\tau\).

The Villain action in Eq.~\eqref{villain_action} may now be rewritten as
\beq
\label{villain_action_fourier_appendix}
    \begin{multlined}
    S_{\rm Villain}= \sum_{\bq, \W_m}\round{\frac{J S^2 }{2 \hbar}|a\bh_{\bq}\f^{(p)}_{\bq}(\W_m)-2\p\bm^{(p)}_{\bq}(\W_m)|^2 +\al S^2 K(\W_m) |\f^{(p)}_{\bq}(\W_m)-2\p c^{(p)}_{\bq}(\W_m) |^2}\\
    +  2\al S^2  \sum_{\bq,\W_m} \bar{\kappa}_{-\bq}\left(\f^{(p)}_{\bq}(\W_m)-2\p c^{(p)}_{\bq}(\W_m)\right)L(\W_m)   + \xi \al S^2\sum_{\bq}|\bar{\kappa}_{\bq}|^2\,,
    \end{multlined}
\eeq
where \(K(\W_m)=\left(|\W_m|-(\de_\tau\W_m^2)/2\p\right)\) is the dissipative kernel in frequency space,
\beq
    L(\W_m)=\frac{\p^2\de_\tau^2}{(\be \hbar)^{7/2}}\square{\sum_{\tau\in \mathcal{I}}\sum_{\tau'\in \mathcal{J}}\frac{\left(e^{-\io \W_m \tau}-e^{-\io \W_m \tau'}\right)(\tau-\tau')}{\sin^2 \square{\frac{ \pi}{\beta \hbar}(\tau -\tau')} +0^+}}\,,
\eeq
and
\beq
     \xi=\frac{2\p^3 \de_\tau^2}{(\be \hbar)^4}\sum_{\tau\in \mathcal{I}}\sum_{\tau'\in \mathcal{J}}\frac{(\tau-\tau')^2}{\sin^2 \square{\frac{ \pi}{\beta \hbar}(\tau-\tau')}+0^+}\,.
\eeq
We claim that translation invariance fixes \(L(\W_m)\) to zero. Note that \(L(\W_m=0)\) is already zero. Under translation invariance, the Fourier-space fields transform as
\beq
\begin{aligned}
    \mathcal{T}_{\de_\tau}\f^{(p)}_{\bq}(\W_m)= \f^{(p)}_{\bq}(\W_m)e^{-\io \W_m \de_\tau}+\frac{2\p \de_\tau\bar{\kappa}_{\bq}}{\sqrt{\be \hbar}}\de_{\W_m 0}\,,\\
    \mathcal{T}_{\de_\tau}\bm^{(p)}_{\bq}(\W_m)= \bm^{(p)}_{\bq}(\W_m)e^{-\io \W_m \de_\tau}+\frac{ a\de_\tau\bh_{\bq}\bar{\kappa}_{\bq}}{\sqrt{\be \hbar}}\de_{\W_m 0},\\
    \mathcal{T}_{\de_\tau}c^{(p)}_{\bq}(\W_m)= c^{(p)}_{\bq}(\W_m)e^{-\io \W_m \de_\tau}\,,
\end{aligned}
\eeq
leading to the following time-translated action,
\beq
    \begin{multlined}
     \mathcal{T}_{\de_\tau}S_{\rm Villain}=  \sum_{\bq, \W_m}\round{\frac{J S^2 }{2 \hbar}|a\bh_{\bq}\f^{(p)}_{\bq}(\W_m)-2\p\bm^{(p)}_{\bq}(\W_m)|^2 +\al S^2 K(\W_m) |\f^{(p)}_{\bq}(\W_m)-2\p c^{(p)}_{\bq}(\W_m) |^2}\\
    +  2\al S^2  \sum_{\bq,\W_m} \bar{\kappa}_{-\bq}\left(\f^{(p)}_{\bq}(\W_m)-2\p c^{(p)}_{\bq}(\W_m)\right)L(\W_m)e^{-\io \W_m \de_\tau}   + \xi \al S^2\sum_{\bq}|\bar{\kappa}_{\bq}|^2\,,
    \end{multlined}
\eeq
where we used \(K(\W_m=0)=0\) and \(L(\W_m=0)=0\). For time-translation invariance, we must have
\beq
    \begin{multlined}
    \mathcal{T}_{\de_\tau}S_{\rm Villain}-S_{\rm Villain}=2\al S^2  \sum_{\bq,\W_m} \bar{\kappa}_{-\bq}\left(\f^{(p)}_{\bq}(\W_m)-2\p c^{(p)}_{\bq}(\W_m)\right)L(\W_m)\left(e^{-\io \W_m \de_\tau}-1\right)=0\,.
    \end{multlined}
\eeq
Since this holds for all field configurations,
\beq
    L(\W_m)\left(e^{-\io \W_m \de_\tau}-1\right)=0\,.
\eeq
Combined with \(L(\W_m=0)=0\), this proves that \(L(\W_m)=0\) for all \(\W_m\) and justifies the Villain action in Eq.~\eqref{villain_action_fourier}.

We now minimize \(\xi\) in the space of summation prescriptions. For every \(\tau\), the expression
\beq
     \xi(\tau)=\frac{2\p^3 \de_\tau^2}{(\be \hbar)^4}\sum_{\tau'\in \mathcal{J}}\frac{(\tau-\tau')^2}{\sin^2 \square{\frac{ \pi}{\beta \hbar}(\tau-\tau')}+0^+}
\eeq
is minimized for \(\mathcal{J}_{-}=\left\{\tau'=\tau+n\delta_\tau:-\beta\hbar/2\le n\delta_\tau<\beta\hbar/2\right\}\) or \(\mathcal{J}_+=\left\{\tau'=\tau+n\delta_\tau:-\beta\hbar/2< n\delta_\tau\le\beta\hbar/2\right\}\). These two summation intervals are distinct when \(\be \hbar/\de_\tau\) is even, but have the same minimum. Since \(\xi=\sum_{\tau\in \mathcal{I}}\xi(\tau)\), it is minimized when each \(\xi(\tau)\) is individually minimized. We choose \(\mathcal J_-\) for every \(\tau\) as a convenient convention, which corresponds to a relative-time prescription in which the summation interval for \(u=\tau'-\tau\) is held fixed. As shown earlier, this prescription preserves the imaginary-time translation invariance. Among prescriptions that preserve imaginary-time translation invariance, choosing between \(\mathcal{J}_{+}\) and \(\mathcal{J}_{-}\) separately at each \(\tau\) leaves the physics unchanged. Both intervals give the same \(\xi(\tau)\), so these prescriptions yield the same \(\xi\) and hence the same Fourier-space Villain action.

\section{Derivation of the defect action}
\label{sec:derivation_of_the_defect_action}
In this section, we integrate out the spin-wave degrees of freedom to derive the defect action in Eq.~\eqref{defect_action} of the main text. This Gaussian integration is most conveniently carried out in the Fourier basis by integrating out the periodic part of \(\f_{\br}(\tau)\).
The Gaussian integration then yields
\beq
\label{integrate_out_villain}
\begin{multlined}
\int\prod_{\bq,\W_m}\curly{d\f^{(p)}_{\bq}(\W_m)}e^{-S_{\rm Villain }}=Z_{\rm SW}e^{-S_{\rm defect}},
\end{multlined}
\eeq
where \(S_{\rm defect}\) is
\beq
\label{villain_field_action_fourier}
\begin{aligned}
   &S_{\rm defect}= \frac{2\p^2 J S^2}{\hbar}\sum_{\bq,\W_m}\Biggl[    |\bm^{(p)}_\bq(\W_m)|^2 - \frac{  D   |\bh_{-\bq}\cdot \bm^{(p)}_{\bq}(\W_m)|^2}{ \left(    K(\W_m) + D |\bh_{\bq}|^2 \right) } - \frac{  a K(\W_m) \left(\bh_{\bq}\cdot \bm^{(p)}_{-\bq} (-\W_m)\right)c^{(p)}_\bq(\W_m)}{\left(  K(\W_m) +D  |\bh_{\bq}|^2  \right) }\\
   &-\frac{a K(\W_m)c^{(p)}_{-\bq}(-\W_m)\left(\bh_{-\bq}\cdot \bm^{(p)}_{\bq}(\W_m)\right)     }{\left(   K(\W_m) +D  |\bh_{\bq}|^2 \right) }+ \frac{     a^2 K(\W_m) |\bh_{\bq}|^2   |c^{(p)}_\bq(\W_m)|^2  }{ \left(  K(\W_m)+ D|\bh_{\bq}|^2\right)   }\Biggr]+\xi \al S^2 \sum_{\bq}|\bar{\kappa}_\bq|^2\,.
\end{aligned}
\eeq

This effective action is gauge invariant under the gauge transformations of Eq.~\eqref{discrete_gauge_invariance}. We make this invariance manifest by writing the action entirely in terms of the vortex density \(n_{\br}(\tau)\) and vortex current \(\bJ_{\br}(\tau)\). According to the winding equations in Eq.~\eqref{winding_equations}, the fields \(n_{\br}(\tau)\) and \(\bJ_{\br}(\tau)\) are periodic in imaginary time and admit the following Fourier decomposition,
\begin{equation}
\begin{aligned}
&n_{\br}(\tau)= \frac{1}{\sqrt{\be \hbar N}} \sum_{\bq, \W_m}a \round{(\bm^{(p)}_{\bq}(\W_m) \times \bh_{\bq})\cdot\hat{z}}e^{\io \bq\cdot \br}e^{-\io \W_m \tau}\,,\\
&\bJ_{\br}(\tau)= \frac{1}{\sqrt{\be \hbar N}} \sum_{\bq, \W_m} \hat{z}\times \left(\de_\tau g(\W_m)\left(a \bh_{\bq}c^{(p)}_{\bq}(\W_m)-\bm^{(p)}_{\bq}(\W_m)\right)-\frac{ a\de_\tau \bh_{\bq}\bar{\kappa}_\bq \de_{\W_m 0}}{\sqrt{\be \hbar} }\right)\,e^{\io \bq\cdot \br}e^{-\io \W_m \tau}\,,
\end{aligned}
\end{equation}
where \(g(\Omega_m)= (e^{-\io\Omega_m\de_\tau}-1)/\de_\tau\) is the lattice time derivative in frequency space. The action in Eq.~\eqref{villain_field_action_fourier} may be expressed in terms of the Fourier-space vortex density and currents,
\beq
\label{vortex_action}
\begin{multlined}
   S_{\rm defect}= \frac{2\p^2 J S^2}{\hbar}\sum_{\bq,\W_m}\square{   \frac{   D  |n_{\bq}(\W_m)|^2}{a^2 \left(   K(\W_m) + D|\bh_{\bq}|^2  \right) }  + \frac{     K(\W_m) \left(1-\de_{\W_m 0}\right)|\bJ_{\bq}(\W_m)|^2   }{\de_\tau^2|g(\W_m)|^2 \left(  K(\W_m) + D|\bh_{\bq}|^2\right)   } }+\frac{  \xi \be \hbar  \al S^2}{ \de_\tau^2 a^2}  \sum_{\bq}\frac{|\bJ_{\bq}(0)|^2}{|\bh_{\bq}|^2}\,.
\end{multlined}
\eeq
The explicit form of the action is not unique, because the vortex density and current are related by the continuity equation in Eq.~\eqref{discrete_continuity_equation}. In terms of the non-redundant phase-slip and instant-vortex numbers, however, it may be expressed uniquely. Using the instant-vortex and phase-slip decomposition in Eq.~\eqref{general_topological_config}, the vortex density and current take the following Fourier-space form:
\begin{equation}
\begin{aligned}
&n_{\bq}(\W_m) =\rho_{\bq}(\W_m)e^{\io \W_m \de_\tau}\,,\\
&J^{x}_{\bq}(\W_m)=-\frac{\de_\tau}{a} \frac{g(\W_m)}{ h^{x}_{\bq}}e^{\io \W_m \de_\tau}\rho_{\bq}(\W_m)+a h^{y}_{\bq}e^{-\io a\bq\cdot(\hat{x}+\hat{y}) }\sigma_{\bq}(\W_m)\,,\\
&J^{y}_{\bq}(\W_m)=-a h^{x}_{\bq}e^{-\io a\bq\cdot(\hat{x}+\hat{y}) }\sigma_{\bq}(\W_m).
\end{aligned}
\end{equation}
Inserting these relations into Eq.~\eqref{vortex_action} gives the defect action in Eq.~\eqref{defect_action}.

The same result can be obtained more directly by using the gauge invariance of \(S_{\rm defect}\). Since \(S_{\rm defect}\) is unchanged by the choice of gauge, we evaluate Eq.~\eqref{villain_field_action_fourier} in the gauge \(c_{\br}(\tau)=0\). This gauge-fixing still leaves \(\bm_{\bq}(\W_m=0)\) free, since \(c_{\br}(\tau)\) can be kept zero while changing the time-independent part of \(\bm_{\br}(\tau)\) by choosing a gauge transformation \(\lambda_{\br}(\tau)=-\bar{\lambda}_{\br}\) in Eq.~\eqref{discrete_gauge_invariance}. The general Villain configuration in Eq.~\eqref{general_villain_config} then becomes, in Fourier space,
\beq
\label{general_villain_config_fourier}
    \begin{aligned}
    &\bm^{(p)}_{\bq}(\W_m)=\biggl(-\frac{1} {a h^{x}_{\bq}}e^{\io \W_m \de_\tau}\rho_{\bq}(\W_m)\hat{y}+\left(\frac{1-\de_{\W_m 0}}{\de_\tau g(\W_m)}  +C_0\de_{\W_m 0}\right)a \bh_{\bq} e^{-\io a\bq\cdot(\hat{x}+\hat{y}) }\sigma_{\bq}(\W_m)\biggr)\,,\\
     &\bar{\kappa}_{\bq}=\frac{\sqrt{\be \hbar}}{\de_\tau}e^{-\io a\bq\cdot(\hat{x}+\hat{y}) }\sigma_{\bq}(\W_m=0)\,,
    \end{aligned}
\eeq
where \(C_0\) is an undetermined infinite constant. Inserting this gauge-fixed configuration into Eq.~\eqref{villain_field_action_fourier} gives the defect action in Eq.~\eqref{defect_action}, where \(C_0\) drops out.

\section{Defect coupling}
\label{sec:defect_coupling}
The gauge-fixed action in Eq.~\eqref{gauge_fixed_effective_action} is expressed in terms of the Fourier modes \(\bm^{(p)}_{\bq}(\W_m)\) and \(\bar{\kappa}_{\bq}\) of the two-component field \(\bm_{\br}(\tau)\). The quadratic form in \(\bm^{(p)}_{\bq}(\Omega_m)\) can be diagonalized by a lattice Helmholtz decomposition,
\beq
    \bm^{(p)}_{\bq}(\W_m)=\bm_{\bq}^{(l)}(\W_m)+\bm^{(t)}_{\bq}(\W_m)\,,
\eeq
where \(\bm^{(l)}_{\bq}(\W_m)\) and \(\bm^{(t)}_{\bq}(\W_m)\) are the longitudinal and transverse modes on the lattice, respectively, satisfying
\beq
    a(\hat{z}\times \bh_{\bq})\cdot \bm^{(l)}_{\bq}(\W_m)=0 \,,\,a\bh_{-\bq}\cdot \bm^{(t)}_{\bq}(\W_m)=0\,,
\eeq
and are given by
\beq
\label{longitudinal_and_transverse_projections}
     \bm^{(l)}_{\bq}(\W_m)=\frac{ \bh_{-\bq}\cdot \bm^{(p)}_{\bq}(\W_m)}{|\bh_{\bq}|^2}\bh_{\bq}\,,\,\bm^{(t)}_{\bq}(\W_m)=\frac{(\hat{z}\times \bh_{\bq})\cdot \bm^{(p)}_{\bq}(\W_m)}{|\bh_{\bq}|^2}(\hat{z}\times \bh_{-\bq})\,,
\eeq 
Inverting the lattice Laplacian \(|\bh_{\bq}|^2\) in Eq.~\eqref{longitudinal_and_transverse_projections} generically yields noninteger real-space configurations \(\bm^{(l)}_{\br}(\tau)\) and \(\bm^{(t)}_{\br}(\tau)\), so these modes cannot be identified as individual defects. References~\onlinecite{ajiPRL07,ajiPRB09,ajiPRB10} employed a similar decomposition in the continuum limit. The above calculation, however, suggests that an independent treatment of the defects conflicts with the integer constraint at the lattice level and warrants further justification.

In our defect theory, the phase-slip part is purely longitudinal,
\beq
    \bm^{(\sigma)}_{\bq}(\W_m)=\left(\frac{1-\de_{\W_m 0}}{\de_\tau g(\W_m)}  +C_0\de_{\W_m 0}\right)a \bh_{\bq} e^{-\io a\bq\cdot(\hat{x}+\hat{y}) }\sigma_{\bq}(\W_m)\,,
\eeq
but accounts for only part of the longitudinal projection in Eq.~\eqref{longitudinal_and_transverse_projections}. The instant-vortex contribution must therefore contain the remaining longitudinal component and cannot be purely transverse, as can be verified directly by taking the lattice divergence in Eq.~\eqref{villain_rep_vortex}.

\section{Spin correlation functions}
\label{sec:spin_correlation_functions}
\begin{figure}[htbp]
\centering
\includegraphics[scale=0.75]{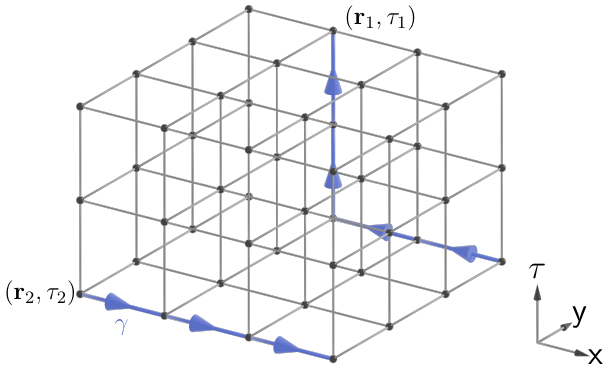}
\caption{Visible portions (blue) of the open space-time path $\gamma$ used to evaluate the spin correlation function. Starting from \((\br_2,\tau_2)\), the path runs along \(+\hat{x}\) to spatial infinity, returns along \(-\hat{x}\) at \(y=y_1\) to \(\br_1\), and then runs along imaginary time at \(\br_1\) from \(\tau_2\) to \(\tau_1\).}
\label{fig:appendix_open_path}
\end{figure}

The two-point correlation function is given by
\beq
   \braket{e^{\io \f_{\br_1}(\tau_1)}e^{-\io \f_{\br_2}(\tau_2)}}=\frac{1}{Z_{\rm Villain}}\sum_{\{ c_{\br}(\tau) , \bm_{\br}(\tau) \}}\int\curly{d\f_\br(\tau)}e^{\io w_\gamma}e^{-S_{\rm Villain}}\,,
\eeq
where \(\gamma\) is any open space-time path starting from the site \(\br=\br_2\) at the time slice \(\tau=\tau_2\) going to the site \(\br=\br_1\) at time slice \(\tau=\tau_1\). Extending Eq.~\eqref{winding_formula} to the path in Fig.~\ref{fig:appendix_open_path} gives
\beq
    w_\gamma=\f_{\br_1}(\tau_1)-\f_{\br_2}(\tau_2)-2\p\sum_{\br=\br_2}^{\infty} m^{x}_{\br}(\tau_2)+2\p\sum_{\br=\br_1}^{\infty} m^{x}_{\br}(\tau_2)+2\p c_{\br_1}(\tau_2)-2\p c_{\br_1}(\tau_1)\,.
\eeq

Separating the Villain fields in \(w_\gamma\) into their periodic and non-periodic components as in Appendix~\ref{sec:time_translation_invariance_appendix} and integrating over \(\f^{(p)}_{\bq}(\W)\) as in Appendix~\ref{sec:derivation_of_the_defect_action}, one gets
\beq
\begin{multlined}
    \braket{e^{\io \f_{\br_1}(\tau_1)}e^{-\io \f_{\br_2}(\tau_2)}}=\braket{e^{\io \f_{\br_1}(\tau_1)}e^{-\io \f_{\br_2}(\tau_2)}}_{\rm SW}\times \braket{\hat{\mathcal{O}}_{\br_1,\br_2}(\tau_1,\tau_2)}_{\rm defect}\,,
\end{multlined}
\eeq
where the spin-wave expectation value is
\beq
    \braket{e^{\io \f_{\br_1}(\tau_1)}e^{-\io \f_{\br_2}(\tau_2)}}_{\rm SW}=\exp\Biggr\{-\frac{D }{2 \be N J S^2 a^2 }\sum_{\W_m,\bq}  \frac{2-e^{\io \bq\cdot \left(\br_1-\br_2\right)}e^{-\io \W_m \left(\tau_1-\tau_2\right)}-e^{-\io \bq\cdot \left(\br_1-\br_2\right)}e^{\io \W_m \left(\tau_1-\tau_2\right)}}{  K(\W_m) +D |\bh_{\bq}|^2 }\Biggr\}\,,
\eeq
and the non-local operator \(\hat{\mathcal{O}}_{\br_1,\br_2}(\tau_1,\tau_2)\) contains only the integer fields and is given by
\beq
\begin{aligned}
    \hat{\mathcal{O}}_{\br_1,\br_2}(\tau_1,\tau_2)&=\exp\Biggr\{\frac{2\io\p (\tau_1-\tau_2)}{\be \hbar \sqrt{N}}\sum_{\bq} \bar{\kappa}_\bq e^{\io \bq\cdot \br_1}+\frac{2\io\p}{\sqrt{\be \hbar N}}\sum_{\W_m,\bq}\frac{\hat{x}\cdot \left(a\bh_{\bq}c^{(p)}_{\bq}(\W_m)-\bm^{(p)}_{\bq}(\W_m)\right)}{a h^{x}_{\bq}}e^{-\io \W_m \tau_2}\left(e^{\io \bq\cdot \br_1}-e^{\io \bq\cdot \br_2}\right)\\
    &+\frac{2 \io \p D}{ \sqrt{\be \hbar N}}\sum_{\W_m,\bq} \left(-\frac{  |\bh_{\bq}|^2c^{(p)}_{\bq}(\W_m)}{ K(\W_m) +D |\bh_{\bq}|^2  }+  \frac{ \bh_{-\bq}\cdot \bm^{(p)}_{\bq}(\W_m)}{ a \left(  K(\W_m) +D |\bh_{\bq}|^2  \right)} \right)\left(e^{\io \bq\cdot \br_1}e^{-\io \W_m \tau_1}-e^{\io \bq\cdot \br_2}e^{-\io \W_m \tau_2}\right)\Biggr\}\,.
\end{aligned}
\eeq
The defect expectation value is computed with respect to \(S_{\rm defect}\),
\beq
    \braket{\hat{\mathcal{O}}_{\br_1,\br_2}(\tau_1,\tau_2)}_{\rm defect}=\frac{1}{Z_{\rm defect}}\sum_{\{ \rho_{\br}(\tau) , \sigma_{\br}(\tau) \}}e^{-S_{\rm defect}}\hat{\mathcal{O}}_{\br_1,\br_2}(\tau_1,\tau_2)\,.
\eeq
The exponent in \(\hat{\mathcal{O}}_{\br_1,\br_2}(\tau_1,\tau_2)\) is gauge-invariant; we make this manifest by writing it in terms of the physical \(n_{\br}(\tau)\) and \(\bJ_{\br}(\tau)\),
\beq
    \begin{multlined}
    \hat{\mathcal{O}}_{\br_1,\br_2}(\tau_1,\tau_2)=\exp\Biggl\{ -\frac{2\io \p}{\sqrt{\be \hbar N}}\sum_{\W_m\neq 0,\bq}\left(\frac{\hat{x}\cdot\left( \hat{z}\times \bJ_{\bq}(\W_m)\right)}{ah^{x}_{\bq}\de_\tau g(\W_m)}\right)\left(e^{\io \bq\cdot \br_1}-e^{\io \bq\cdot \br_2}\right)e^{-\io \W_m \tau_2}\\
    +\frac{2 \io \p D}{ \sqrt{\be \hbar N}}\sum_{\W_m\neq 0,\bq} \left(  \frac{ \bh_{-\bq}\cdot\left( \hat{z}\times \bJ_{\bq}(\W_m)\right)}{ a \de_\tau g(\W_m)\left(  K(\W_m) +D |\bh_{\bq}|^2  \right)} \right)\left(e^{\io \bq\cdot \br_1}e^{-\io \W_m \tau_1}-e^{\io \bq\cdot \br_2}e^{-\io \W_m \tau_2}\right)\\
    +\frac{2\io\p (\tau_1-\tau_2)}{a \de_\tau\sqrt{\be \hbar N}}\sum_{\bq} \frac{\bh_{-\bq}\cdot\left( \hat{z}\times \bJ_{\bq}(\W_m=0)\right)}{|\bh_{\bq}|^2} e^{\io \bq\cdot \br_1}-\frac{2 \io \p}{ a^2\sqrt{\be \hbar N}}\sum_{\bq} \left( \frac{  h^{y}_{-\bq}  n_{\bq}(\W_m=0)}{  h^{x}_{\bq}\left(  |\bh_{\bq}|^2  \right)}\right)\left(e^{\io \bq\cdot \br_1}-e^{\io \bq\cdot \br_2}\right)\Biggr\}\,.
    \end{multlined}
\eeq
In terms of \(\rho_{\br}(\tau)\) and \(\sigma_{\br}(\tau)\),
\beq
    \begin{aligned}
    \hat{\mathcal{O}}_{\br_1,\br_2}(\tau_1,\tau_2)&=\exp\Biggr\{2 \io \p \sum_{\tau=\tau_2}^{\tau_1-\de_\tau}\sigma_{\br_1-a\hat{x}-a\hat{y}}(\tau) -\frac{2 \io \p }{ \sqrt{\be \hbar N}}\sum_{\W_m,\bq}\left(e^{\io \bq\cdot \br_1}e^{-\io \W_m \tau_1}-e^{\io \bq\cdot \br_2}e^{-\io \W_m \tau_2}\right)\times\\
    & \left(  \frac{ K(\W_m)(1-\de_{\W_m 0})e^{-\io a\bq \cdot (\hat{x}+\hat{y})} \sigma_{\bq}(\W_m)}{  \de_\tau g(\W_m)\left(  K(\W_m) +D |\bh_{\bq}|^2  \right)}+ \frac{ D h^{y}_{-\bq} e^{\io \W_m \de_\tau}\rho_{\bq}(\W_m)}{ a^2 h^{x}_{\bq} \left(  K(\W_m) +D |\bh_{\bq}|^2  \right)} \right) \Biggr\}\,.
    \end{aligned}
\eeq
Since the phase-slip number \(\sigma_{\br_1-a\hat{x}-a\hat{y}}(\tau)\) is an integer, the first term in the exponent contributes only a factor of unity and may be dropped. The operator then reduces to the one inside the defect average in Eq.~\eqref{two_point_defect_correlation}.

The sum over \(\sigma_{\br}(\tau)\) may be traded for an integral over the continuous field \(\sigma^{(c)}_{\br}(\tau)\) and a sum over its Poisson dual \(\varsigma_{\br}(\tau)\),
\beq
\begin{aligned}
    & \braket{\hat{\mathcal{O}}_{\br_1,\br_2}(\tau_1,\tau_2)}_{\rm defect}=\frac{1}{Z_{\rm defect}}\int \{d\sigma^{(c)}_{\br}(\tau)\}\sum_{\{\rho_{\br}(\tau),\varsigma_{\br}(\tau)\}}e^{-S_{\rm defect}}\exp\Biggr\{-\frac{2 \io \p }{\sqrt{\be \hbar N}}\sum_{\W_m,\bq}\left(e^{\io \bq\cdot \br_1 }e^{-\io \W_m \tau_1 }-e^{\io \bq\cdot \br_2}e^{-\io \W_m \tau_2}\right)\\
    &\times\left(\frac{ K(\W_m)(1-\de_{\W_m 0}) e^{-\io a \bq\cdot \left( \hat{x}+\hat{y}\right)}\sigma^{(c)}_{\bq}(\W_m) }{\de_\tau g(\W_m) \left(  K(\W_m) +D |\bh_{\bq}|^2  \right) }  + \frac{D h^{y}_{-\bq} e^{\io \W_m \de_\tau}\rho_{\bq}(\W_m) }{ a^2 h^{x}_{\bq} \left(  K(\W_m) +D |\bh_{\bq}|^2  \right)}\right)+2 \io\p \sum_{\br,\tau} \sigma^{(c)}_{\br}(\tau)\varsigma_{\br}(\tau)\Biggr\}\,.
    \end{aligned}
\eeq
Similarly applying the Poisson summation formula to the defect partition function in Eq.~\eqref{defect_partition_sum} yields
\beq
    Z_{\rm defect}=\int \{d\sigma^{(c)}_{\br}(\tau)\}\sum_{\{\rho_{\br}(\tau),\varsigma_{\br}(\tau)\}}e^{-S_{\rm defect}}\exp\Biggr\{2 \io\p \sum_{\br,\tau} \sigma^{(c)}_{\br}(\tau)\varsigma_{\br}(\tau)\Biggr\}\,.
\eeq
Integrating out \(\sigma^{(c)}_{\br}(\tau)\), the defect expectation value may be rewritten as 
\beq
\label{defect_expectation_poisson_formula}
\begin{aligned}
    & \braket{\hat{\mathcal{O}}_{\br_1,\br_2}(\tau_1,\tau_2)}_{\rm defect}=\frac{Z_{\sigma^{(c)}}}{Z_{\rm defect}}\sum_{\{\rho_{\br}(\tau),\varsigma_{\br}(\tau)\}}\exp\Biggr\{-\frac{2\p^2 J S^2}{\hbar}\sum_{\W_m, \bq}  \mathcal{M}_{\rho \rho}(\bq, \W_m) |\rho_{\bq}(\W_m)|^2 +\sum_{\W_m,\bq} \frac { \hbar }{ 2 J S^2 \mathcal{M}_{\sigma \sigma}(\bq, \W_m)}\\
    &\times \Biggl(\frac{ 2\p J S^2}{\hbar} \mathcal{M}_{ \rho\sigma}(\bq, \W_m)\rho_{-\bq}(-\W_m) +\frac{ \io K(\W_m) (1-\de_{\W_m 0})e^{-\io a \bq\cdot \left( \hat{x}+\hat{y}\right)} \left(e^{\io \bq\cdot \br_1 }e^{-\io \W_m \tau_1 }-e^{\io \bq\cdot \br_2}e^{-\io \W_m \tau_2}\right)}{\sqrt{\be \hbar N}\de_\tau g(\W_m) \left(  K(\W_m) +D|\bh_{\bq}|^2  \right) } -\frac{\io \varsigma_{-\bq}(-\W_m)}{\de_\tau}\Biggr)\\
    &\times \Biggl(\frac{ 2\p J S^2}{\hbar} \mathcal{M}_{\sigma \rho}(\bq, \W_m)\rho_{\bq}(\W_m) +\frac{ \io K(\W_m) (1-\de_{\W_m 0})e^{\io a \bq\cdot \left( \hat{x}+\hat{y}\right)} \left(e^{-\io \bq\cdot \br_1 }e^{\io \W_m \tau_1 }-e^{-\io \bq\cdot \br_2}e^{\io \W_m \tau_2}\right)}{\sqrt{\be \hbar N}\de_\tau g(-\W_m) \left(  K(\W_m) +D|\bh_{\bq}|^2  \right) } -\frac{\io \varsigma_{\bq}(\W_m)}{\de_\tau}\Biggr)\\
    &-\frac{2 \io \p D }{a^2\sqrt{\be \hbar N}}\sum_{\W_m,\bq}\left(e^{\io \bq\cdot \br_1 }e^{-\io \W_m \tau_1 }-e^{\io \bq\cdot \br_2}e^{-\io \W_m \tau_2}\right)\left(  \frac{ h^{y}_{-\bq} e^{\io \W_m \de_\tau}\rho_{\bq}(\W_m) }{ h^{x}_{\bq} \left(  K(\W_m) +D|\bh_{\bq}|^2  \right)}\right)\Biggr\}\,,
    \end{aligned}
\eeq
where
\beq
	Z_{\sigma^{(c)}}=\int \{d\sigma^{(c)}_{\br}(\tau)\}\exp\Biggr\{-\frac{2\p^2 J S^2}{\hbar}\sum_{\W_m, \bq}  \mathcal{M}_{\sigma \sigma}(\bq, \W_m) |\sigma^{(c)}_{\bq}(\W_m)|^2\Biggr\}\,.
\eeq
Equation~\eqref{defect_expectation_poisson_formula} is a summation on the integer fields \(\varsigma_{\br}(\tau)\). For large \(D\), we note that
\beq
\begin{aligned}
    &\braket{\hat{\mathcal{O}}_{\br_1,\br_2}(\tau_1,\tau_2)}_{\rm defect}\approx \frac{Z_{\sigma^{(c)}}}{Z_{\rm defect}}\sum_{\{\rho_{\br}(\tau),\varsigma_{\br}(\tau)\}}\exp\Biggr\{-S_{\rm BKT}-\sum_{\W_m,\bq} \frac { \hbar }{ 2 J S^2 \de_\tau^2 \mathcal{M}_{\sigma \sigma}(\bq, \W_m)} | \varsigma_{\bq}(\W_m)|^2\\
    &-\frac{2 \io \p  }{a^2\sqrt{\be \hbar N}}\sum_{\W_m,\bq}\left(e^{\io \bq\cdot \br_1 }e^{-\io \W_m \tau_1 }-e^{\io \bq\cdot \br_2}e^{-\io \W_m \tau_2}\right)\left(  \frac{ h^{y}_{-\bq} e^{\io \W_m \de_\tau}\rho_{\bq}(\W_m) }{ h^{x}_{\bq} \left(  |\bh_{\bq}|^2  \right)}\right)\Biggr\}\,.
    \end{aligned}
\eeq
As \(\mathcal{M}_{ \sigma \sigma}(\bq, \W_m)\to 0\), the \(\varsigma_{\br}(\tau)\)-sum is primarily restricted to the \(\varsigma_{\br}(\tau)=0\) sector, with the \(\varsigma_{\br}(\tau)\neq0\) contribution being exponentially suppressed. Similarly restricting to the \(\varsigma_{\br}(\tau)=0\) sector in \(Z_{\rm defect}\) and explicitly performing the frequency sums, one gets
\beq
\label{integrate_out_sigma}
\begin{aligned}
    &
    \braket{e^{\io \f_{\br_1}(\tau_1)}e^{-\io \f_{\br_2}(\tau_2)}}=
    \exp\Biggr\{-\frac{ \hbar}{ 2 N J S^2 a^2 \de_\tau }\sum_{\bq}  \frac{2-e^{\io \bq\cdot \left(\br_1-\br_2\right)}\de_{\tau_1 \tau_2}-e^{-\io \bq\cdot \left(\br_1-\br_2\right)}\de_{\tau_1 \tau_2}}{|\bh_{\bq}|^2}\Biggr\}\\
    &\times \frac{1}{Z_{\rm BKT}}\sum_{\{\rho_{\br}(\tau)\}}\exp\Biggr\{-S_{\rm BKT}-\frac{2 \io \p }{\sqrt{N}a^2}\sum_{\bq} \left(\frac {   h_{-\bq}^{y}}{  |\bh_{\bq}|^2 h^{x}_{\bq}   }\right)  \left(e^{\io \bq\cdot \br_1 } \rho_{\bq}(\tau_1-\de_\tau)-e^{\io \bq\cdot \br_2} \rho_{\bq}(\tau_2-\de_\tau)\right)\Biggr\} ,
    \end{aligned}
\eeq
where
\beq
    Z_{\rm BKT}=\sum_{\{\rho_{\br}(\tau)\}}e^{-S_{\rm BKT}}\,.
\eeq
For \(\tau_1\neq \tau_2\), the spin-wave part,
\beq
    \exp\Biggr\{-\frac{ \hbar}{  N J S^2 a^2 \de_\tau }\sum_{\bq}  \frac{1}{|\bh_{\bq}|^2}\Biggr\}\,,
\eeq
vanishes in the thermodynamic limit. For \(\tau_1=\tau_2\), the correlation function takes the BKT form,
\beq
\begin{aligned}
    &
    \braket{e^{\io \f_{\br_1}(\tau_1)}e^{-\io \f_{\br_2}(\tau_1)}}=
    \exp\Biggr\{-\frac{ \hbar}{2  N J S^2 a^2\de_\tau  }\sum_{\bq}  \frac{2-e^{\io \bq\cdot \left(\br_1-\br_2\right)}-e^{-\io \bq\cdot \left(\br_1-\br_2\right)}}{|\bh_{\bq}|^2}\Biggr\}\\
    &\times \frac{\sum_{\{\bar{\rho}_{\br}\}}\exp\Biggr\{-\frac{2\p^2 J  S^2 \de_\tau}{ a^2 \hbar}  \sum_{\bq}
		\frac{  |\bar{\rho}_{\bq}|^2 } {  |\bh_{\bq}|^2 }-\frac{2 \io \p }{\sqrt{ N}a^2}\sum_{\bq}  \left(e^{\io \bq\cdot \br_1 }-e^{\io \bq\cdot \br_2}\right)\left(\frac {   h_{-\bq}^{y}  \bar{\rho}_{\bq}}{  |\bh_{\bq}|^2h^{x}_{\bq}   }\right) \Biggr\} }{\sum_{\{\bar{\rho}_{\br}\}}\exp\Biggr\{-\frac{2\p^2 J  S^2 \de_\tau}{ a^2 \hbar}  \sum_{\bq}
		\frac{  |\bar{\rho}_{\bq}|^2 } {  |\bh_{\bq}|^2 } \Biggr\}}\,,
    \end{aligned}
\eeq
where \(\bar{\rho}_{\bq}=\rho_{\bq}(\tau_1-\de_\tau)\). Note that Eq.~\eqref{integrate_out_sigma} relies on the large-\(D\) limit only through the restriction to the \(\varsigma_{\br}(\tau)=0\) sector and holds whenever the phase slips can be integrated out as continuous fields.
\onecolumngrid

\makeatletter
\global\let\auto@bib\@empty
\makeatother
\end{bibunit}

\end{document}